\documentclass[10pt,journal]{IEEEtran}

\usepackage{amsmath,amssymb,bm,mathtools,upgreek}
\usepackage{amsthm}

\usepackage{graphicx}
\graphicspath{{figure/}}
\usepackage[caption=false,font=footnotesize]{subfig}
\usepackage{xcolor}
\usepackage{cite}
\usepackage{algorithm}
\usepackage{algpseudocode}
\usepackage{booktabs,multirow,array}
\usepackage{stfloats}
\usepackage{url}
\usepackage{tikz}
\usetikzlibrary{arrows.meta,positioning,calc,fit,backgrounds,shapes.geometric}
\usepackage[colorlinks=true,linkcolor=blue,citecolor=blue,urlcolor=black]{hyperref}

\newtheorem{theorem}{Theorem}
\newtheorem{proposition}{Proposition}
\theoremstyle{definition}
\newtheorem{remark}{Remark}
\theoremstyle{plain}
\newcommand{\vect}[1]{\bm{\mathrm{#1}}}
\newcommand{\mat}[1]{\bm{\mathrm{#1}}}
\newcommand{\ten}[1]{\bm{\mathcal{#1}}}
\newcommand{\set}[1]{\mathcal{#1}}

\newcommand{\tr}{\operatorname{tr}}
\newcommand{\diag}{\operatorname{diag}}
\newcommand{\rank}{\operatorname{rank}}

\begin{document}
\bstctlcite{IEEEexample:BSTcontrol}

\title{Paradigm Shift of Cooperative ISAC: From Multi-band to Co-frequency Configuration}

\author{Yining~Xu,~\IEEEmembership{Student Member,~IEEE},
Cunhua~Pan,~\IEEEmembership{Senior Member,~IEEE},
Jun~Tang,~\IEEEmembership{Student Member,~IEEE}, 
Hong~Ren,~\IEEEmembership{Member,~IEEE}, Dongming~Wang,~\IEEEmembership{Member,~IEEE}, Yongming~Huang,~\IEEEmembership{Fellow,~IEEE} and Jiangzhou~Wang,~\IEEEmembership{Fellow,~IEEE}%
\thanks{Yining Xu, Cunhua Pan, Jun Tang, Hong Ren,  and Jiangzhou Wang are with the National Mobile Communications Research Laboratory, Southeast University, Nanjing, China (e-mail: \{yining.xu, cpan, 230268160, hren, j.wang\}@seu.edu.cn). Dongming Wang and Yongming Huang are with Purple Mountain Laboratories, Nanjing, China (e-mail: \{wangdm, ymhuang\}@seu.edu.cn). Corresponding authors: Cunhua Pan and Jiangzhou Wang.}}

\maketitle

\begin{abstract}
This paper investigates two cooperative integrated sensing and communication (ISAC) paradigms: multi-band cooperative ISAC and co-frequency cooperative ISAC. In the multi-band paradigm, each access point (AP) is assigned a dedicated frequency band to eliminate co-channel interference. A tensor-decomposition-based method is first introduced to estimate sensing parameters locally at each AP, followed by information fusion for cooperative sensing.
%  However, the multi-band paradigm assigns orthogonal spectrum resources to different APs, limiting its applicability to future 6G networks. 
Although this setup is straightforward to implement, assigning
orthogonal frequency bands to different APs causes the total sensing
bandwidth to increase linearly with the number of cooperating APs,
which limits its scalability in spectrum-constrained 6G networks.
 To address this limitation, we advocate a co-frequency configuration, where all APs share the same frequency band. In this paradigm, we propose a signal processing method for co-frequency cooperative ISAC. Specifically, the received signal containing co-frequency interference is formulated as a tensor. Then, we exploit the special structure of the
received signal tensors across different APs. Based on this structure, we design a tensor-based signal processing algorithm for single-AP parameter estimation which circumvents the impact of co-frequency interference, and then design a co-frequency data association and information fusion method to achieve cooperative sensing. Simulation results demonstrate that the proposed co-frequency paradigm achieves comparable sensing accuracy and robustness with lower spectrum usage and computational overhead than the multi-band paradigm.

\end{abstract}


\section{Introduction}
\IEEEPARstart{I}{ntegrated} sensing and communication (ISAC) is widely regarded as a key enabling technology for sixth-generation (6G) networks since it can enable cellular infrastructure to simultaneously support wireless data transmission and radio-based environmental perception by sharing uniform spectrum and hardware \cite{8999605}.
%  Therefore, it is widely regarded as a key enabling technology for sixth-generation (6G) networks \cite{9737357,8999605}. 
% This integration allows communication signals to be exploited for target detection, parameter estimation and localization, thereby extending conventional wireless networks from connectivity-oriented platforms to intelligent systems capable of perceiving their surrounding environments.
%  Such capability is particularly important to the emerging low-altitude economy, in which unmanned aerial vehicles (UAVs) are expected to support applications such as infrastructure inspection and emergency response\cite{9456851}. 
%  These applications require not only reliable communication links but also continuous localization and situational awareness over wide service areas.
  Such capability is particularly important to the emerging low-altitude
economy, in which unmanned aerial vehicles (UAVs) are expected to
support applications such as infrastructure inspection and emergency
response \cite{9456851}. However, sensing from a single access
point (AP) is insufficient to meet the sensing requirements
of these applications because of its limited observation geometry. It is vulnerable to blockage, weak
target reflections and unfavorable viewing angles
\cite{Li2022MultiPointISAC,Zhang2025FronthaulBeamforming}. These limitations motivate the concept of cooperative ISAC, in which multiple geographically distributed APs jointly observe the same targets and fully exploit spatial diversity to improve coverage, localization precision and robustness.

Existing studies on cooperative ISAC have investigated a broad range of topics, including beamforming optimization \cite{demirhan2025cell}, performance analysis \cite{11493459}, power allocation \cite{11080227}, and target detection \cite{10494224}. These studies provide an important foundation for the design and evaluation of cooperative ISAC networks. 
Nevertheless, cooperative sensing-oriented signal processing remains a central issue and requires focused investigation because the sensing gains provided by distributed APs ultimately depend on how their observations are processed, how target parameters are extracted and associated, and how the resulting sensing information is fused. 

In practical deployments, cooperative ISAC systems can face significant interference problems, which must be accounted for when designing sensing signal processing techniques. To address the interference problem, a common and easy-to-deploy approach is to allocate orthogonal frequency bands to different APs, allowing their sensing echoes to be processed independently without co-frequency interference. 
% This substantially simplifies the design of signal-processing algorithms for cooperative sensing. 
Under this multi-band cooperative ISAC paradigm, several signal-processing methods have been developed. Tang et al. \cite{JunTang} employed tensor decomposition for local parameter estimation at each AP and subsequently fused the estimated parameters across multiple APs. Xu et al. \cite{11622501} constructed equivalent virtual antenna arrays through tensor unfolding and fused the AP-wise signal subspaces to directly localize targets, avoiding explicit parameter association and post-estimation fusion. Liu et al. \cite{Liu2025CFISAC} adopted the symbol-level fusion and continuous optimization to jointly estimate target locations and absolute velocities while reducing grid-induced estimation errors. Pucci et al. \cite{Pucci2025CooperativeML} developed an OTFS-based cooperative maximum-likelihood framework that jointly processes the signals received by multiple monostatic APs at a fusion center and directly estimates the target position. These methods improve cooperative sensing through different signal processing techniques. However, these works shared a common limitation: separating the sensing observations of different APs generally requires orthogonal frequency resources, causing the required bandwidth to increase with the number of cooperating APs.

Spectrum is a scarce resource in 6G communication networks
\cite{10054381}. Consequently, the multi-band architecture is difficult
to scale in dense cooperative networks because its spectrum requirement
increases with the number of cooperating APs. A natural alternative is
to allow all APs to reuse the same frequency band, thereby preventing
the sensing bandwidth from scaling with the network size. However, spectrum reuse introduces co-frequency interference, which may degrade sensing performance. It is noted that beamforming-based interference management has been
extensively studied in cooperative ISAC.
 For example, Wang et al. \cite{Wang2024MultiCellInterference} developed a three-dimensional MIMO precoding method to suppress inter-cell communication interference and sensing interference associated with targets in other cells. Zhang et al. \cite{Zhang2025AntiUAVBeamforming} jointly optimized cooperative transmit and receive beamformers to mitigate interference from communication-only BSs, residual self-interference and clutter. These studies focus on beamforming design rather than parameter estimation from co-frequency interference generated when multiple APs illuminate the same set of targets. However, the above works considered different interference models and
processing objectives and did not address parameter estimation under
the co-frequency interference considered in this paper.

Relatively few studies have addressed signal processing techniques for co-frequency interference in cooperative ISAC. In related work, Chen and Wang \cite{Chen2025RadiationFootprint} optimized AP activation in cell-free cooperative ISAC, selecting participating APs to reduce interference imposed on networks sharing the same spectrum.  Cheng et al. \cite{Cheng2024NetworkedBeamforming} investigated cooperative target detection in networked ISAC through coordinated transmit beamforming while satisfying the communication signal-to-interference-plus-noise ratio (SINR) requirements. However, this work focused on target detection and still did not address target-parameter estimation.

As discussed above, existing studies on cooperative sensing address interference by allocating orthogonal frequency bands to separate AP-wise observations \cite{JunTang,11622501,Liu2025CFISAC,Pucci2025CooperativeML} or by activating one AP at a time within bandwidth-constrained cooperative ISAC networks \cite{Chen2025RadiationFootprint}. Motivated by this gap, this paper investigates two cooperative ISAC paradigms: multi-band cooperative ISAC and co-frequency
cooperative ISAC. First, we consider the multi-band paradigm,
in which dedicated frequency bands are assigned to different
APs. We then
extend our investigation from multi-band cooperative ISAC to
co-frequency cooperative ISAC. To address the resulting co-frequency
interference, we develop a signal processing framework that
integrates parameter estimation, data association, and information
fusion by investigating the special
structure of received signal observations. To the best of our knowledge, this is the first paper to investigate target-parameter estimation for co-frequency cooperative ISAC.
% In summary, this paper investigates two cooperative ISAC paradigms:
% multi-band cooperative ISAC and co-frequency cooperative ISAC. First, we consider the multi-band
% paradigm, in which dedicated frequency bands are assigned to different
% APs, enabling local sensing parameter estimation followed by multi-AP
% data association and information fusion. We then extend our investigation from multi-band cooperative ISAC to
% co-frequency cooperative ISAC, in which all APs share the same
% frequency band. To address the resulting co-frequency interference, we
% develop a signal processing framework that integrates parameter
% estimation, data association, and information fusion for cooperative
% sensing based on the special structure of the received signal tensors.
The main contributions are summarized as follows:
\begin{enumerate}
\item We model two cooperative ISAC paradigms: multi-band cooperative ISAC and co-frequency cooperative ISAC, and compare the differences between their received signals. In the multi-band paradigm, we adopt a tensor-decomposition-based method for local parameter estimation at each AP, followed by multi-AP data association and information fusion. 
\item We propose a tensor-based
signal processing algorithm for single-AP parameter estimation that
circumvents the impact of co-frequency interference in the co-frequency paradigm. To this end, we represent the received signal containing co-frequency
interference as a third-order tensor and exploit its special structure across different APs.
% To enable this algorithm, the received signal containing co-frequency
% interference is formulated as a third-order tensor, and its special
% structure across different APs is exploited.
% \item We additionally establish the receive-column common-angle structure of same-band cooperative tensors and develop a gridless mode-1 ESPRIT and constrained ray-association method for multi-target 3D localization. The method does not require the mixed bistatic delays and Doppler shifts to remain rank-one after tensor addition.
\item We propose a co-frequency data association and information fusion method to achieve cooperative sensing building upon the single-AP parameter estimates obtained by the preceding tensor-based signal processing algorithm. 

\item We provide extensive numerical simulations to validate the performance of these two paradigms, which demonstrate that the co-frequency paradigm achieves comparable accuracy and robustness with lower
spectrum and computational overhead.
%  The A-optimal allocation is expressed as a convex semidefinite program for a fixed active set, embedded in an iterative pruning procedure with a minimum three-AP observability constraint and a solver-failure equal-power safeguard. The full cooperative monostatic CRLB derivation is moved to the appendix so that the main text remains focused on design.
\end{enumerate}

The remainder of this paper is organized as follows.
Section~\ref{sec:system} presents the network geometry, waveform model and signal models for multi-band and co-frequency cooperative ISAC.
Section~\ref{sec:accuracy} describes the parameter estimation and data
fusion methods for multi-band cooperative sensing.
Section~\ref{sec:resource} provides the tensor-based signal processing, data association, and information fusion methods for
co-frequency cooperative sensing.
Section~\ref{sec:simulation} presents the simulation results.
Finally, Section~\ref{sec:conclusion} concludes the paper.
% The conditional CRLB and the coordinate-domain Fisher information matrix (FIM) are derived in Appendix~\ref{app:crlb}.

\textit{Notations:} Scalars, vectors, matrices, and tensors are denoted by $y$, $\mathbf{y}$, $\mathbf{Y}$ and $\mathcal{Y}$, respectively. The matrix $\mat I_N$ denotes the $N\times N$ identity matrix. The operators $(\cdot)^{\mathrm{T}}$, $(\cdot)^{\mathrm{H}}$, and $(\cdot)^\dagger$ denote transpose, Hermitian transpose, and pseudoinverse, respectively. $\|\ten Y\|_F$, $\|\vect y\|_2$, and $|y|$ denote the Frobenius norm, Euclidean norm, and scalar modulus, respectively. $\mathrm{vec}(\mat Y)$ denotes the column-wise vectorization of $\mat Y$, and $\dim(\mathcal S)$ denotes the dimension of a vector space $\mathcal S$. $\rank(\mat Y)$ and $\operatorname{col}(\mat Y)$ denote the rank and column space of $\mat Y$, respectively. $\operatorname{span}(\mat Y)$ denotes the space spanned by the columns of $\mat Y$, and $\diag(\vect y)$ forms a diagonal matrix from $\vect y$. For a unit-norm vector $\vect u$, $\operatorname{Proj}_{\vect u}(\vect v)=\vect u\vect u^{\mathrm{T}}\vect v$ denotes the orthogonal projection of $\vect v$ onto $\vect u$. $\mathbb{C}$ denotes the complex field, and $\cap$ denotes set intersection. The symbols $\circ$, $\otimes$, and $\odot$ denote the outer, Kronecker, and Khatri--Rao products. An $N$th-order tensor $\mathcal{Y}$ is rank one if it can be represented as the outer product of $N$ vectors, i.e., $\mathcal{Y}
=
\vect a^{(1)}\circ\vect a^{(2)}
\circ\cdots\circ\vect a^{(N)}.$
% \begin{equation}
% \mathcal{Y}
% =
% \vect a^{(1)}\circ\vect a^{(2)}
% \circ\cdots\circ\vect a^{(N)}.
% \end{equation}
For a rank-$R$ tensor, $\mat A^{(n)}=[\vect a^{(n)}_1,\cdots,\vect a^{(n)}_R]\in\mathbb{C}^{I_n\times R}$ denotes its $n$th factor matrix. Its mode-$n$ unfolding is expressed as $\mat Y_{(n)}
=
\mat A^{(n)}\mat\Lambda
\left(
\mat A^{(N)}\odot\cdots\odot
\mat A^{(n+1)}\odot
\mat A^{(n-1)}\odot\cdots\odot
\mat A^{(1)}
\right)^{\mathrm{T}},$
% \begin{equation}
% \end{equation}
where $\mat\Lambda=\operatorname{diag}(\lambda_1,\cdots,\lambda_R)$ and $\lambda_r$ denotes the weight of the $r$th rank-one component. The tensor rank is defined as the minimum number of rank-one components required to represent $\mathcal{Y}$.

\section{System Models}\label{sec:system}
\subsection{Network Geometry and Waveform Model}
\begin{figure*}[!t]
\centering
\includegraphics[width=0.9\textwidth]{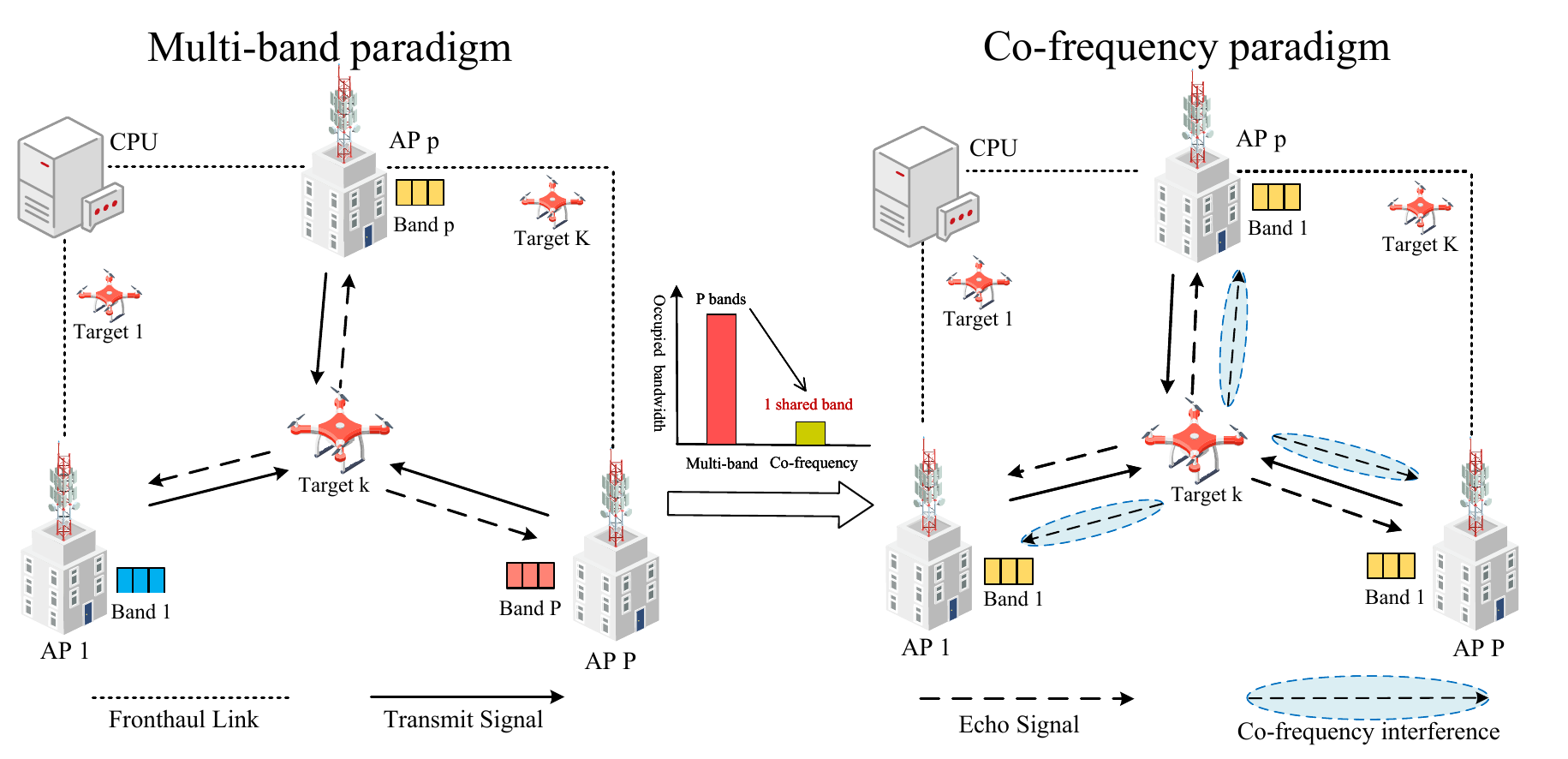}
\caption{System models for multi-band and co-frequency cooperative ISAC paradigms.}
\label{fig:system_overview}
\end{figure*}

As illustrated in Fig.~\ref{fig:system_overview}, we  consider $P$ synchronized access points (APs), indexed by $\set P=\{1,\cdots,P\}$, which jointly sense $K$ targets. AP $p$ is located at $\vect s_p=[x_p,y_p,z_p]^{\mathrm{T}}$ and is equipped with an $L=N_v\times N_h$ uniform planar array (UPA), where $N_v$ and
$N_h$ denote the numbers of antenna elements along the vertical
and horizontal dimensions, respectively. The position and velocity of target $k$ are $\vect q_k=[q_k^x,q_k^y,q_k^z]^{\mathrm{T}}$ and $\vect v_k=[v_k^x,v_k^y,v_k^z]^{\mathrm{T}}$, respectively. The APs are connected to a central processing unit (CPU) through fronthaul links, over which the locally estimated sensing parameters are transmitted to the CPU for data association and information fusion.
% A central processing unit (CPU) collects the sensing parameters locally estimated at each AP over the fronthaul links for data association and information fusion.

It is assumed that each sensing interval comprises $N$ OFDM symbols and $M$ subcarriers, with subcarrier spacing $\Delta f$ and symbol duration $T_s$. Let $x_{m,n}$ denote the known symbol transmitted on subcarrier $m$ and OFDM symbol $n$. The corresponding transmitted signal for AP $p$ is given by
\begin{equation}
x_p(t)=\sum_{n=0}^{N-1}\sum_{m=0}^{M-1}
x_{m,n}e^{j2\pi m\Delta f(t-nT_s)}.
\end{equation}
Let $\theta_{p,k}$ and $\phi_{p,k}$ denote the local elevation and azimuth of target $k$ at AP $p$. With half-wavelength spacing, we further define
\begin{align}
\rho_{p,k}=\cos\theta_{p,k}, \quad \nu_{p,k}=\sin\theta_{p,k}\cos\phi_{p,k}.
\end{align}
Thus, the vertical and horizontal steering vectors are respectively expressed as
\begin{align}
\vect a_v(\rho_{p,k})&=[1,e^{j\pi\rho_{p,k}},\cdots,e^{j\pi(N_v-1)\rho_{p,k}}]^{\mathrm{T}},\\
\vect a_h(\nu_{p,k})&=[1,e^{j\pi\nu_{p,k}},\cdots,e^{j\pi(N_h-1)\nu_{p,k}}]^{\mathrm{T}}.
\end{align}
Accordingly, the steering vector is 
\begin{align}
    \label{eq:steering_vector}
\vect a_{p,k}(\rho_{p,k},\nu_{p,k})=\vect a_v(\rho_{p,k})\otimes\vect a_h(\nu_{p,k})
.
\end{align}

\subsection{Multi-band Cooperative ISAC Model}
In the multi-band paradigm, each AP is assigned an orthogonal frequency band $\set B_p$, where
$\set B_p\cap\set B_q=\emptyset$ for $p\neq q$
\cite{Liu2025CFISAC,JunTang,11622501}. Hence, AP $p$ processes only
its monostatic echoes. For target $k$, the round-trip delay and Doppler
shift are respectively given by
\begin{equation}
\tau_{p,k}=\frac{2\|\vect q_k-\vect s_p\|_2}{c},\qquad
f_{p,k}=\frac{2}{\lambda}\vect u_{p,k}^{\mathrm{T}}\vect v_k,
\end{equation}
where $\vect u_{p,k}=(\vect q_k-\vect s_p)/
\|\vect q_k-\vect s_p\|_2$ is the unit direction vector from AP $p$
to target $k$, $c$ is the speed of light and $\lambda$ is the
carrier wavelength. The time-delay-domain monostatic channel at AP $p$ is modeled as
\begin{equation}\label{eq:ac_time_delay_channel}
\begin{aligned}
\mat H_p(t,\tau)
&=\sum_{k=1}^{K}\alpha_{p,k}\delta(\tau-\tau_{p,k})\\
&\quad\times\vect a_{p,k}(\rho_{p,k},\nu_{p,k})
\vect a_{p,k}(\rho_{p,k},\nu_{p,k})^{\mathrm{H}}
e^{j2\pi f_{p,k}t},
\end{aligned}
\end{equation}
where $\alpha_{p,k}$ is the complex channel gain. Then, performing the Fourier
transform (FT) on delay $\tau$ and sampling the received signal at $t=nT_s$ gives
\begin{equation}\label{eq:ac_discrete_channel}
\begin{aligned}
\mat H_{p,m,n}
&=\sum_{k=1}^{K}\alpha_{p,k}
\vect a_{p,k}(\rho_{p,k},\nu_{p,k})\\
&\quad\times\vect a_{p,k}(\rho_{p,k},\nu_{p,k})^{\mathrm{H}}
e^{-j2\pi m\Delta f\tau_{p,k}}e^{j2\pi f_{p,k}nT_s}.
\end{aligned}
\end{equation}
% for $m=0,\cdots,M-1$ and $n=0,\cdots,N-1$.
Accordingly, the received frequency-domain signal at AP $p$ is represented as
\begin{equation}\label{eq:ac_received_vector}
\vect y_{p,m,n}
=\mat H_{p,m,n}\vect f_p x_{m,n}
+\vect n_{p,m,n},
\end{equation}
where $\vect f_p\in\mathbb C^{L\times1}$ is the beamforming
vector, $x_{m,n}$ is the sensing symbol, and
$\vect n_{p,m,n}\in\mathbb C^{L\times1}$ is the additive white
Gaussian noise (AWGN) vector. Then, we remove the effects of known symbols as  
%Dividing by the known sensing symbol gives
\begin{equation}\label{eq:ac_symbol_removal}
\hat{\vect y}_{p,m,n}
=\frac{\vect y_{p,m,n}}{x_{m,n}}
=\mat H_{p,m,n}\vect f_p
+\hat{\vect n}_{p,m,n},
\end{equation}
where $\hat{\vect n}_{p,m,n}=\vect n_{p,m,n}/x_{m,n}$ denotes the
processed  noise vector.

By substituting \eqref{eq:ac_discrete_channel} into
\eqref{eq:ac_symbol_removal} and stacking the resulting received vectors
over the $N$ OFDM symbols and $M$ subcarriers, the received signal can be
formulated as the following third-order tensor
\begin{equation}\label{eq:signal_tensor}
\ten Y_p= \ten S_p + \ten N_p,
\end{equation}
where 
\begin{equation}\label{eq:ac_tensor}
\begin{aligned}
\ten S_p
&=\sum_{k=1}^{K}\alpha_{p,k}
\vect a(\rho_{p,k},\nu_{p,k})
\circ\vect d(f_{p,k})\circ\vect c(\tau_{p,k}),
\end{aligned}
\end{equation} 
with
\begin{align} 
\vect a(\rho_{p,k},\nu_{p,k})
=\vect a_{p,k}(\rho_{p,k},\nu_{p,k})
\vect a_{p,k}(\rho_{p,k},\nu_{p,k})^{\mathrm{H}}\vect f_p,
\end{align}
\begin{align} 
\vect d(f_{p,k})
=[1,e^{j2\pi f_{p,k}T_s},\cdots,
e^{j2\pi f_{p,k}(N-1)T_s}]^{\mathrm{T}},
\end{align}
\begin{align} 
\vect c(\tau_{p,k})
=[1,e^{-j2\pi\Delta f\tau_{p,k}},\cdots,
e^{-j2\pi(M-1)\Delta f\tau_{p,k}}]^{\mathrm{T}},
\end{align}
and $\ten N_p\in\mathbb C^{L\times N\times M}$ is the processed noise tensor. 
% \begin{align*}
% \vect d(f)&=[1,e^{j2\pi fT_s},\cdots,
% e^{j2\pi f(N-1)T_s}]^{\mathrm{T}},\\
% \vect c(\tau)&=[1,e^{-j2\pi\Delta f\tau},\cdots,
% e^{-j2\pi(M-1)\Delta f\tau}]^{\mathrm{T}}.
% \end{align*}
% , and $\vect c(\tau_{p,k})=[1,e^{-j2\pi \Delta f\tau_{p,k}},\cdots,e^{-j2\pi (M-1)\Delta f\tau_{p,k}}]^{\mathrm{T}}$. 
% {\color{red}Supplement the definition of $\vect d(f_{p,k})$ and $\vect c(\tau_{p,k})$ here.}
%  The conventional
% multi-band benchmark assigns $p_p^{\rm AC}$ independently to each AP.
% Its network-wide power is therefore $P_{\rm AC}=\sum_{p=1}^{B}p_p^{\rm AC}$,
% which generally increases with the number of cooperating APs. Each observation
% retains a rank-$K$ monostatic angle--Doppler--delay structure and contains an
% independent receiver-noise realization. With $MN$ resource elements per
% protected block, the aggregate time-frequency resource consumption is $BMN$.

\subsection{Co-frequency Cooperative ISAC Model}
% As shown in Fig. \ref{fig:system_overview}, the co-frequency paradigm adopts a shared-spectrum sensing model, which means the bands can be deduced from $P$ to $1$. The remaining $P-1$ bands can be used for communications.
% As shown in Fig. \ref{fig:system_overview}, the co-frequency paradigm adopts a shared-spectrum sensing model, reducing the number of frequency bands required for sensing from $P$ to $1$, thereby freeing up the remaining $P-1$ bands for communications.
As shown in Fig.~\ref{fig:system_overview}, the co-frequency paradigm adopts a shared-spectrum sensing model, in which all APs perform sensing exclusively over the same frequency band $\set B_1$. This reduces the number of frequency bands required for sensing from $P$ to $1$, thereby freeing up the remaining $P-1$ bands for communications.
Accordingly, the signal received at AP $p$ contains the monostatic signal tensor $\ten S_p$, the equivalent noise tensor $\ten N_p$, and the co-frequency interference tensor $\ten I_p$. The target-reflected echoes of the signals transmitted by all APs other than AP $p$ are regarded as co-frequency interference. Therefore, $\ten I_p$ consists of $P-1$ bistatic signal tensors.
% $\set A\subseteq\{1,\cdots,B\}$ denote the active AP set. All APs in
% $\set A$ transmit simultaneously on one common OFDM grid $\set B$ under the
% network-wide constraint
% \begin{equation}\label{eq:total_power}
% \sum_{t\in\set A}p_t=P_{\rm tot},\qquad p_t\geq 0.
% \end{equation}
For the bistatic link
$(p,q)$, the bistatic delay and Doppler shift are expressed as
% \begin{align}
% \tau_{p,q,k}=\frac{\|\vect q_k-\vect s_p\|_2+
% \|\vect q_k-\vect s_q\|_2}{c}, \quad f_{p,q,k}=\frac{1}{\lambda}
% \left(\vect u_{p,k}+\vect u_{q,k}\right)^{\mathrm{T}}\vect v_k.
% \end{align}
\begin{align}
\tau_{p,q,k}&=\frac{\|\vect q_k-\vect s_p\|_2+
\|\vect q_k-\vect s_q\|_2}{c},\\
f_{p,q,k}&=\frac{1}{\lambda}
\left(\vect u_{p,k}+\vect u_{q,k}\right)^{\mathrm{T}}\vect v_k.
\end{align}
Assuming that the same OFDM symbol is reused across all APs and the inter-AP line-of-sight (LoS) components can
be removed based on prior knowledge \cite{zihuanwang,10494224,chen2026joint}, the time-delay-domain channel of bistatic link $(p,q)$ is modeled as
\begin{equation}\label{eq:ra_time_delay_channel}
\begin{aligned}
\mat H_{p,q}(t,\tau)
&=\sum_{k=1}^{K}\alpha_{p,q,k}\delta(\tau-\tau_{p,q,k})
\vect a_{p,k}(\rho_{p,k},\nu_{p,k})\\
&\quad\times\vect a_{q,k}(\rho_{q,k},\nu_{q,k})^{\mathrm{H}}
e^{j2\pi f_{p,q,k}t},
\end{aligned}
\end{equation}
where $\alpha_{p,q,k}$ is the complex propagation gain of the bistatic path. Then, applying the Fourier
transform (FT) of delay $\tau$ and sampling the received signal at $t=nT_s$ gives
\begin{equation}\label{eq:ra_discrete_channel}
\begin{aligned}
\mat H_{p,q,m,n}
&=\sum_{k=1}^{K}\alpha_{p,q,k}
\vect a_{p,k}(\rho_{p,k},\nu_{p,k})\\
&\quad\times\vect a_{q,k}(\rho_{q,k},\nu_{q,k})^{\mathrm{H}}
e^{-j2\pi m\Delta f\tau_{p,q,k}}
e^{j2\pi f_{p,q,k}nT_s}.
\end{aligned}
\end{equation}
Then, the frequency-domain signal at AP $p$ can be expressed as
\begin{align}\label{eq:ra_received_vector}
\vect y_{p,m,n}
=\mat H_{p,m,n}\vect f_p x_{m,n}+ \sum_{q \ne p}\mat H_{p,q,m,n}\vect f_q x_{m,n} 
+\vect n_{p,m,n}.
\end{align}
% where $\mat H_{p,q,m,n}\in\mathbb C^{L\times L}$ denotes the discrete frequency-domain channel from receive AP $p$ to transmit AP $q$, and $\vect n_{p,m,n}\in\mathbb C^{L\times1}$ is the AWGN vector at AP $p$. 
Then, we remove the effects of known symbols as 
%Dividing by the known sensing symbol gives
\begin{align}\label{eq:ra_symbol_removal}
\hat{\vect y}_{p,m,n}
&=\frac{\vect y_{p,m,n}}{x_{m,n}}=\mat H_{p,m,n}\vect f_p + \sum_{q \ne p}\mat H_{p,q,m,n}\vect f_q 
+\hat{\vect n}_{p,m,n}.
\end{align}
% where $\hat{\vect n}_{p,m,n}=\vect n_{p,m,n}/x_{m,n}$ is the equivalent noise. 

By substituting \eqref{eq:ra_discrete_channel} into
\eqref{eq:ra_symbol_removal} and stacking the resulting received vectors
over the $N$ OFDM symbols and $M$ subcarriers, the received signal can be
formulated as the following third-order tensor

% Consequently, the received tensor at AP $q$ is

\begin{equation}\label{eq:receive_sum}
\ten Y_p=\ten S_{p}+\ten I_p+\ten N_p, \quad \ten I_p=\sum_{\substack{q=1\\q\neq p}}^{P}\ten B_{p,q},
\end{equation}
% For notational compactness, define the power-scaled path gain
% $\alpha_{p,q,k}=\sqrt{p_p}\alpha_{p,q,k}$ and the effective bistatic spatial response
% \begin{equation}\label{eq:ra_effective_steering}
% \vect a(\rho_{p,k},\nu_{p,k},\rho_{q,k},\nu_{q,k})
% =\vect a_{q,k}(\rho_{q,k},\nu_{q,k})\vect a_{p,k}(\rho_{p,k},\nu_{p,k})^{\mathrm{H}}\vect f_p.
% \end{equation}
% Equivalently, define $g_{p,q,k}^{\rm RA}=\alpha_{p,q,k}\vect a_{p,k}(\rho_{p,k},\nu_{p,k})^{\mathrm{H}}\vect f_p$, such that the spatial response can be written as $g_{p,q,k}^{\rm RA}\vect a_{q,k}(\rho_{q,k},\nu_{q,k})$. This equivalent form makes explicit that all links terminating at AP $q$ share the receive steering vector $\vect a_{q,k}(\rho_{q,k},\nu_{q,k})$.
% The contribution of bistatic link $(p,q)$ after sensing-symbol removal is therefore
% \begin{align}
% \hat{\vect y}_{p,q,m,n}
% =\sum_{k=1}^{K}&\alpha_{p,q,k}
% \vect a(\rho_{p,k},\nu_{p,k},\rho_{q,k},\nu_{q,k})\notag\\
% &\times e^{-j2\pi m\Delta f\tau_{p,q,k}}
%  e^{j2\pi f_{p,q,k}nT_s}.
% \end{align}
% Stacking $\hat{\vect y}_{p,q,m,n}$ over the $N$ OFDM symbols and $M$ subcarriers gives the bistatic link tensor
where $\ten B_{p,q}\in\mathbb C^{L\times N\times M}$ is the bistatic signal tensor from AP $q$ to AP $p$, denoted as
\begin{align}\label{eq:link_tensor}
\ten B_{p,q}=\sum_{k=1}^{K}\alpha_{p,q,k}
\vect a(\rho_{p,k},\nu_{p,k},\rho_{q,k},\nu_{q,k})
\circ\vect d(f_{p,q,k})\circ\vect c(\tau_{p,q,k}),
\end{align}
with
\begin{align} 
\vect a(\rho_{p,k},\nu_{p,k},\rho_{q,k},\nu_{q,k}) = \vect a_{p,k}(\rho_{p,k},\nu_{p,k})\vect a_{q,k}(\rho_{q,k},\nu_{q,k})^{\mathrm{H}}\mathbf{f}_q,
\end{align}
\begin{align} 
    \vect d(f_{p,q,k})=[1,e^{j2\pi f_{p,q,k}T_s},\cdots,e^{j2\pi f_{p,q,k}(N-1)T_s}]^{\mathrm{T}},
\end{align}
\begin{align} 
    \vect c(\tau_{p,q,k})=[1,e^{-j2\pi \Delta f\tau_{p,q,k}},\cdots,e^{-j2\pi (M-1)\Delta f\tau_{p,q,k}}]^{\mathrm{T}}.
\end{align}

\section{Multi-band Cooperative Sensing Design}
In this section, we first formulate parameter estimation as a tensor decomposition problem. Then, we present the data association and information fusion methods performed at the CPU for multi-band cooperative sensing.
\label{sec:accuracy}
\subsection{Single-AP Parameter Estimation}
The received signal in the multi-band paradigm \eqref{eq:signal_tensor} is free from co-frequency interference and exhibits a rank-\(K\) structure under distinct target parameters. It exhibits a canonical polyadic tensor structure. The parameters can be estimated by decomposing the received tensor $\ten Y_p$ into its rank-one components \cite{blind_signal}. The canonical polyadic decomposition of the tensor is given by
\begin{align}
\min_{\mathbf{A}_p,\mathbf{D}_p,\mathbf{C}_p}
\left\|
\mathcal{Y}_p
-
\sum_{k=1}^{K}
\alpha_{p,k}
\mathbf{a}(\rho_{p,k},\nu_{p,k})
\circ
\mathbf{d}(f_{p,k})
\circ
\mathbf{c}(\tau_{p,k})
\right\|_{F}^{2},
\label{eq:tensor_cp}
\end{align}
% processes the independently observed tensors $\ten Y_p$. 
% For each AP,  is a rank-$K$ tensor under distinct target parameters. 
% Its factors matrices represent receive angle, Doppler, and round-trip delay, respectively. 
where $\mathbf{A}_p$, $\mathbf{D}_p$ and $\mathbf{C}_p$ are three factor matrices, denoted as $\mathbf{A}_p=[\mathbf{a}(\rho_{p,1},\nu_{p,1}),\cdots,\mathbf{a}(\rho_{p,K},\nu_{p,K})]$, $\mathbf{D}_p=[\mathbf{d}(f_{p,1}),\cdots,\mathbf{d}(f_{p,K})]$, and $\mathbf{C}_p=[\mathbf{c}(\tau_{p,1}),\cdots,\mathbf{c}(\tau_{p,K})]$, respectively.
% The estimation of the factor matrices from the tensor can be formulated as the following problem:
Problem \eqref{eq:tensor_cp} can be solved by the estimation of signal parameters via rotational invariance techniques (ESPRIT) \cite{zhouzhou}. 
%or subspace-based methods \cite{ruoyu_zhang}. 
Subsequently, estimating the parameters from the factor matrices constitutes a typical single-tone parameter estimation problem, which can be formulated as follows
\begin{align}
    \label{eq:recover_angle}
(\hat{\rho}_{p,k},\hat{\nu}_{p,k})
=
\arg\max_{\rho_{p,k},\nu_{p,k}}
\frac{
\left|
\hat{\mathbf{a}}_k^{\mathrm{H}}
\mathbf{a}(\rho_{p,k},\nu_{p,k})
\right|
}{
\left\|
\hat{\mathbf{a}}_k
\right\|_2
\left\|
\mathbf{a}(\rho_{p,k},\nu_{p,k})
\right\|_2
},
\end{align}
\begin{align}
\label{eq:recover_doppler}
\hat{f}_{p,k}
=
\arg\max_{f_{p,k}}
\frac{
\left|
\hat{\mathbf{d}}_k^{\mathrm{H}}
\mathbf{d}(f_{p,k})
\right|
}{
\left\|
\hat{\mathbf{d}}_k
\right\|_2
\left\|
\mathbf{d}(f_{p,k})
\right\|_2
},
\end{align}
\begin{align}
    \label{eq:recover_delay}
\hat{\tau}_{p,k}
=
\arg\max_{\tau_{p,k}}
\frac{
\left|
\hat{\mathbf{c}}_k^{\mathrm{H}}
\mathbf{c}(\tau_{p,k})
\right|
}{
\left\|
\hat{\mathbf{c}}_k
\right\|_2
\left\|
\mathbf{c}(\tau_{p,k})
\right\|_2
}.
\end{align}
Problem \eqref{eq:recover_angle} can be efficiently solved through a reduced-dimensional search based on Lagrange optimization \cite{zhou2026mixednearfieldfarfieldlocalization}. Problems \eqref{eq:recover_doppler} and \eqref{eq:recover_delay} can be solved by a one-dimensional search over the corresponding parameter space \cite{zhouzhou}.
%  or least squares (LS) estimation \cite{fusion_yiningxu}. 
% \begin{equation}
% \hat{\set E}_b=\{\hat\tau_{b,k},\hat f_{b,k},
% \hat\theta_{b,k},\hat\phi_{b,k}\}_{k=1}^{K}.
% \end{equation}
% The multilinear representation of the tensor preserves the parameter pairing within one AP and avoids a multidimensional grid search \cite{JunTang}. 
Thus, the range and local direction are estimated as $\hat{d}_{p,k}=\frac{c\hat{\tau}_{p,k}}{2}$ and
\begin{align}
\hat{\vect u}_{p,k}^{\rm loc}&=
[\sin\hat\theta_{p,k}\cos\hat\phi_{p,k},
\sin\hat\theta_{p,k}\sin\hat\phi_{p,k},
\cos\hat\theta_{p,k}]^{\mathrm{T}}.
\end{align}
Let $\phi_p^{\rm B}$ denote the orientation angle of AP $p$. The rotation matrix $\mat R_p(\phi_p^{\rm B})$ that transforms the local UPA coordinate system into the global coordinate system is given by $\mat R_p=
\begin{bmatrix}
\cos(\phi_p^{\rm B}) & \sin(\phi_p^{\rm B}) & 0\\
-\sin(\phi_p^{\rm B}) & \cos(\phi_p^{\rm B}) & 0\\
0 & 0 & 1
\end{bmatrix}.$
% \begin{equation}\label{eq:ap_rotation_matrix}
% \mat R_p=
% \begin{bmatrix}
% \cos(\phi_p^{\rm B}) & \sin(\phi_p^{\rm B}) & 0\\
% -\sin(\phi_p^{\rm B}) & \cos(\phi_p^{\rm B}) & 0\\
% 0 & 0 & 1
% \end{bmatrix}.
% \end{equation}
The target's position is estimated as
\begin{equation}\label{eq:basic_mono_position}
\hat{\vect q}_{p,k}=\vect s_p+\hat d_{p,k}\mat R_p
\hat{\vect u}_{p,k}^{\rm loc}.
\end{equation}

\subsection{Data Association and Information Fusion}
Because the tensor decomposition is performed independently at each AP, its inherent permutation ambiguity may assign different local indices to the same target. Therefore, the AP-wise estimates must be associated before cooperative information fusion. Following the minimum spanning tree (MST)-based multi-AP data association method in \cite{JunTang}, we construct a weighted graph using the \(PK\) local position candidates obtained from \eqref{eq:basic_mono_position}. Only candidates from different APs are connected, and each edge is weighted by the Euclidean distance between the corresponding position estimates. Since estimates associated with the same physical target are generally closer than those associated with different targets, removing the \(K-1\) largest edges from the MST partitions the graph into \(K\) clusters \cite{PrimShortest,KruskalOn}. The candidates in each cluster are associated with the same target and form the index set $
\set C_k
=
\left\{(p,i)\mid
\hat{\vect q}_{p,i}\text{ belongs to the }k\text{th cluster}
\right\}
$ for subsequent cooperative fusion.

% The target ordering is determined independently at each AP and may therefore differ across APs. We associate the $PK$ local position candidates by constructing a graph whose vertices are $\hat{\vect q}_{p,k}$. Edges are allowed only between estimates from different APs and are weighted by Euclidean distance. Removing the $K-1$ largest edges of the minimum spanning tree (MST) yields $K$ clusters \cite{PrimShortest,KruskalOn}. 
% This graph construction follows the principle that estimates of one physical targets are spatially closer than estimates of different UAVs.

% Let $\set C_k$ denote the index set associated with target $k$. 
 Thus, the multi-band cooperative information fusion can be constructed by solving the following optimization problem
\begin{align}\label{eq:ac_fusion}
\hat{\vect q}_{k}=\arg\min_{\vect q}\;&
\frac{\displaystyle\sum_{(p,i)\in\set C_k}w_{p,k}
\left\lvert\hat d_{p,i}-\left\lVert\vect q-\vect s_p\right\rVert_2\right\rvert}
{\displaystyle\sum_{(p,i)\in\set C_k}w_{p,k}}\notag\\
&+\mu\frac{\displaystyle\sum_{(p,i)\in\set C_k}w_{p,k}
\left\lVert\mat R_p\hat{\vect u}_{p,i}^{\rm loc}-\vect u_p(\vect q)\right\rVert_2}
{\displaystyle\sum_{(p,i)\in\set C_k}w_{p,k}},
\end{align}
where $\vect u_p(\vect q)=(\vect q-\vect s_p)/\|\vect q-\vect s_p\|_2$ and $\mu$ balances the range and directional residuals. The path-loss weights are chosen as $w_{p,k}=\|\vect q-\vect s_p\|_2^{-4}$. The optimization problem in \eqref{eq:ac_fusion} is solved using a quasi-Newton method initialized at $
\overline{\vect q}_k=
\frac{1}{|\set C_k|}
\displaystyle\sum_{(p,i)\in\set C_k}
\hat{\vect q}_{p,i}
$. 

\subsection{Computational Complexity}
\begin{algorithm}[!t]
\caption{Multi-band Cooperative Sensing Algorithm}
\label{alg:accuracy}
\small
\begin{algorithmic}[1]
\Statex \textbf{Step 1: Single-AP Parameter Estimation}
\For{$p=1,\cdots,P$}
\State Solve Problem \eqref{eq:tensor_cp} to obtain  \(\hat{\mathbf{A}}_p\), \(\hat{\mathbf{D}}_p\), and \(\hat{\mathbf{C}}_p\).
\State Solve Problems \eqref{eq:recover_angle}, \eqref{eq:recover_doppler} and \eqref{eq:recover_delay} to obtain  $\{\hat{\rho}_{p,k},\hat{\nu}_{p,k},\hat{f}_{p,k},\hat{\tau}_{p,k}\}_{k=1}^{K}$.
\State Estimate the target's position $\hat{\vect q}_{p,k}$ via \eqref{eq:basic_mono_position}.
\EndFor
\Statex \textbf{Step 2: Data Association and Information Fusion}
\State Perform the data association with the MST algorithm.
\For{$k=1,\cdots,K$}
\State Solve Problem \eqref{eq:ac_fusion} to obtain the final target position $\hat{\vect q}_{k}$ via the quasi-Newton method.
\EndFor
\end{algorithmic}
\end{algorithm}
The multi-band cooperative sensing algorithm is summarized in
Algorithm~\ref{alg:accuracy}. Its complexity can be analyzed according to the
two steps in the algorithm. In Step~1, solving Problem~\eqref{eq:tensor_cp} at each AP
requires forming the spatial covariance and extracting its signal subspace,
with complexities $\mathcal O(L^2MN)$ and $\mathcal O(L^3)$, respectively.
Recovering the elevation and azimuth parameters in
\eqref{eq:recover_angle} requires
$\mathcal O(KL(G_{\theta}+G_{\phi}+I_{\rm ref}))$, where $G_{\theta}$ and
$G_{\phi}$ denote the elevation and azimuth search-grid sizes, respectively,
and $I_{\rm ref}$ denotes the number of local parameter-refinement iterations.
The one-dimensional Doppler and delay searches in
\eqref{eq:recover_doppler} and \eqref{eq:recover_delay} require
$\mathcal O(KNG_f)$ and $\mathcal O(KMG_{\tau})$, respectively, where $G_f$
and $G_{\tau}$ are the corresponding search-grid sizes. Computing the $K$
local target positions via \eqref{eq:basic_mono_position} requires
$\mathcal O(K)$. 
In Step~2, the MST-based data association requires $\mathcal O(P^2K^2)$.
Solving \eqref{eq:ac_fusion} for all $K$ targets using the quasi-Newton method
requires $\mathcal O(I_{\rm f}PK)$ operations, where $I_{\rm f}$ denotes the
number of cooperative-fusion iterations.
\section{Co-frequency Cooperative Sensing Design}\label{sec:resource}
In this section, we first explore the special structure of the co-frequency
signal tensor. By exploiting this
structure, we develop a tensor-based signal processing algorithm to estimate
the paired angles of arrival (AoA) at each AP. We then present the co-frequency data
association and information fusion algorithm building upon the single-AP parameter estimates.
% \begin{figure*}[!t]
% \centering
% \includegraphics[width=0.85\textwidth]{figure/show.pdf}
% \caption{Illustration of the received signal structure under the co-frequency paradigm.}
% \label{fig:show}
% \end{figure*}
\subsection{Tensor-based Signal Processing Algorithm}
Unlike the multi-band paradigm, the received signal under the
co-frequency paradigm contains co-frequency interference.
The following \textbf{Theorem \ref{thm:receive_factorization}} exploits the special structure of the received
signal and provides the basis for developing the subsequent
signal processing algorithm.
\begin{theorem}\label{thm:receive_factorization}
The received signal under the co-frequency paradigm at AP $p$ can be expressed as
\begin{align}\label{eq:receive_angle_factorization}
\ten Y_p=\sum_{k=1}^{K}&\vect a_{p,k}(\rho_{p,k},\nu_{p,k})\circ
\Bigg[\beta_{p,k}\mat Z(f_{p,k},\tau_{p,k})\notag\\
&+\sum_{\substack{q=1\\q\neq p}}^{P}\chi_{p,q,k}
\mat Z(f_{p,q,k},\tau_{p,q,k})\Bigg],
\end{align}
where $\beta_{p,k}=\alpha_{p,k}\vect a_{p,k}(\rho_{p,k},\nu_{p,k})^{\mathrm{H}}\vect f_p$, $\chi_{p,q,k}=\alpha_{p,q,k}\vect a_{q,k}(\rho_{q,k},\nu_{q,k})^{\mathrm{H}}\vect f_q$, $\mat Z(f_{p,k},\tau_{p,k})=\vect d(f_{p,k})\circ\vect c(\tau_{p,k})$ and $\mat Z(f_{p,q,k},\tau_{p,q,k})=\vect d(f_{p,q,k})\circ\vect c(\tau_{p,q,k}).$ 
% Moreover, the Doppler--delay matrices associated with the two types of paths
% are defined as
% \begin{align}
% \mat Z(f_{p,k},\tau_{p,k})
% &=\vect d(f_{p,k})\circ\vect c(\tau_{p,k}),\label{eq:mono_Z_definition}\\
% \mat Z(f_{p,q,k},\tau_{p,q,k})
% &=\vect d(f_{p,q,k})\circ\vect c(\tau_{p,q,k}).
% \label{eq:bi_Z_definition}
% \end{align}
% Here, $\beta_{p,k}$ is the effective monostatic gain, whereas
% $\chi_{p,q,k}$ is the effective gain of the bistatic link from AP $q$ to AP
% $p$.
\end{theorem}

\begin{proof}
    % Recalling \eqref{eq:receive_sum}, the structure of the received signal is illustrated in Fig. \ref{fig:show}. 
% Starting from \eqref{eq:receive_sum}, we expand the monostatic component
% $\ten S_p$ and the aggregate co-frequency interference component
% $\ten I_p=\sum_{\substack{q=1\\q\neq p}}^{P}\ten B_{p,q}$. We then introduce
% the Doppler--delay matrices and substitute the effective gains $\beta_{p,k}$
% and $\chi_{p,q,k}$ defined in the theorem statement. These operations yield
% the sequence of equivalent expressions in
% \eqref{eq:receive_factorization_proof}. Its final expression is identical to
% \eqref{eq:receive_angle_factorization}, which completes the proof.

Recalling \eqref{eq:receive_sum}, we expand the monostatic component $\ten S_{p}$ and the aggregate co-frequency component $\ten I_p=\sum_{\substack{q=1\\p\neq q}}^{P}\ten B_{p,q}$. Subsequently, we introduce the Doppler–delay matrices defined in Theorem 1 and substitute the equivalent gains \(\beta_{p,k}\) and \(\chi_{p,q,k}\), thereby obtaining the sequence of equivalent expressions in \eqref{eq:receive_factorization_proof}. The final equality in \eqref{eq:receive_factorization_proof} coincides with \eqref{eq:receive_angle_factorization}, thereby completing the proof.
\end{proof}

\begin{remark}
\textbf{Theorem~\ref{thm:receive_factorization}} exploits the special structure of the co-frequency signal. It further reveals a noteworthy conclusion. The co-frequency interference destroys the original canonical polyadic tensor structure
of the received signal defined in \eqref{eq:tensor_cp}. It is generally regarded as an adverse factor that degrades parameter-estimation performance. However, its disruption of the parameter structures
in different dimensions is not  consistent. 
Specifically,
co-frequency interference mainly destroys the separable structures in the
Doppler and delay dimensions, whereas, in the spatial dimension, all
propagation paths associated with target $k$ and terminating at AP $p$ still
share the same angle factor matrix. 
% In other words, although different
% propagation paths are coupled in the delay and Doppler domains, their spatial
% arrival directions still retain a certain common structure. 
Based on this
property, through appropriate signal separation and structured processing, the
spatial information of each propagation path can be further extracted
from the co-frequency signal tensor, thereby providing exploitable
spatial observation information for subsequent cooperative sensing.
\end{remark}

\begin{figure*}[!b]
\noindent\rule{\textwidth}{0.4pt}
%\vspace{2pt}
\begin{equation}\label{eq:receive_factorization_proof}
\resizebox{0.99\textwidth}{!}{$
\begin{aligned}
\ten Y_p
&=\ten S_p+\ten I_p=\ten S_p+\sum_{\substack{q=1\\q\neq p}}^{P}\ten B_{p,q}\\
&=\sum_{k=1}^{K}\alpha_{p,k}\vect a(\rho_{p,k},\nu_{p,k})
\circ\vect d(f_{p,k})\circ\vect c(\tau_{p,k})
+\sum_{k=1}^{K}\sum_{\substack{q=1\\q\neq p}}^{P}
\alpha_{p,q,k}\vect a(\rho_{p,k},\nu_{p,k},\rho_{q,k},\nu_{q,k})
\circ\vect d(f_{p,q,k})\circ\vect c(\tau_{p,q,k})\\
&=\sum_{k=1}^{K}\alpha_{p,k}\vect a(\rho_{p,k},\nu_{p,k})
\circ\mat Z(f_{p,k},\tau_{p,k})
+\sum_{k=1}^{K}\sum_{\substack{q=1\\q\neq p}}^{P}
\alpha_{p,q,k}\vect a(\rho_{p,k},\nu_{p,k},\rho_{q,k},\nu_{q,k})
\circ\mat Z(f_{p,q,k},\tau_{p,q,k})\\
&=\sum_{k=1}^{K}\beta_{p,k}\vect a_{p,k}(\rho_{p,k},\nu_{p,k})
\circ\mat Z(f_{p,k},\tau_{p,k})
+\sum_{k=1}^{K}\vect a_{p,k}(\rho_{p,k},\nu_{p,k})
\circ\left[\sum_{\substack{q=1\\q\neq p}}^{P}\chi_{p,q,k}
\mat Z(f_{p,q,k},\tau_{p,q,k})\right]\\
&=\sum_{k=1}^{K}\vect a_{p,k}(\rho_{p,k},\nu_{p,k})
\circ\left[\beta_{p,k}\mat Z(f_{p,k},\tau_{p,k})
+\sum_{\substack{q=1\\q\neq p}}^{P}\chi_{p,q,k}
\mat Z(f_{p,q,k},\tau_{p,q,k})\right].
\end{aligned}$}
\end{equation}
\end{figure*}

According to Theorem~\ref{thm:receive_factorization}, we define the transmit-collapsed
Doppler--delay matrix associated with target $k$ at receive AP $p$ as
\begin{align}\label{eq:collapsed_factor}
\mat G_{p,k}
={}&\beta_{p,k}\mat Z(f_{p,k},\tau_{p,k})+\sum_{\substack{q=1\\q\neq p}}^{P}\chi_{p,q,k}
\mat Z(f_{p,q,k},\tau_{p,q,k}).
\end{align}
% It is noted that the matrix $\mat G_{p,k}$ is generally not rank one because
% the signals transmitted by different APs have different delay and Doppler
% parameters. 
Then, by performing the mode-1 unfolding of the received tensor $\ten Y_p$, the factor matrices \(\mat A_p\) and $\mat G_{p,k}$ can be separated as follows
\begin{align}\label{eq:mode1_model}
\mathbf{Y}_{p}^{\left( 1 \right)}&=\left[ \mathbf{a}_{p,1}(\rho _{p,1},\nu _{p,1}),\cdots,\mathbf{a}_{p,K}(\rho _{p,K},\nu _{p,K}) \right] \left[ \begin{array}{c}
	\mathrm{vec}^{\mathrm{T}}(\mathbf{G}_{p,1})\\
	\vdots\\
	\mathrm{vec}^{\mathrm{T}}(\mathbf{G}_{p,K})\\
\end{array} \right] \nonumber\\
&= \mathbf{A}_p\mathbf{G}_p^{\mathrm{T}},
\end{align}
where $\mat Y_{p}^{(1)}\in\mathbb C^{L\times MN}$ denotes the mode-1 unfolding of
$\ten Y_p$. 
%$
% \mat A_p=
% \left[\vect a_{p,1}(\rho_{p,1},\nu_{p,1}),\cdots,
% \vect a_{p,K}(\rho_{p,K},\nu_{p,K})\right]
% \in\mathbb C^{L\times K}
% $
% Define the angle steering matrix as
% \begin{equation*}
% \mat A_p=
% \left[\vect a_{p,1}(\rho_{p,1},\nu_{p,1}),\cdots,
% \vect a_{p,K}(\rho_{p,K},\nu_{p,K})\right]
% \in\mathbb C^{L\times K}.
% \end{equation*}
% and collect the composite Doppler--delay signatures in
% \begin{equation*}
% \mat G_p=
% \left[\vecop(\mat Z_{p,1}),\cdots,
% \vecop(\mat Z_{p,K})\right]
% \in\mathbb C^{MN\times K}.
% \end{equation*}
% and $\mat Y_{p}^{(1)}\in\mathbb C^{L\times MN}$ denotes the mode-1 unfoldings of
% $\ten Y_p$, respectively. 
% Therefore, the mode-1 unfolding
% preserves the receive-angle factor matrix $\mat A_p$, although the
% Doppler--delay matrices $\mat Z_{p,k}$ are generally not rank one
% because of co-frequency signal superposition.
%  In particular,
% \begin{equation}\label{eq:mode1_column_space}
% \operatorname{col}\!\left(\mat Y_{p,(1)}\right)
% \subseteq\operatorname{span}(\mat A_p).
% \end{equation}
\begin{theorem}
\label{thm:common_angle}
 If
$
\rank(\mat A_p)=
\rank(\mat G_p)=K,
$
we have
\begin{align}
\operatorname{col}\!\left(\mat Y_{p}^{(1)}\right)
=
\operatorname{span}(\mat A_p).
\end{align}
% regardless of the individual ranks of the composite Doppler--delay
% matrices $\{\mat Z_{p,k}^{\rm RA}\}_{k=1}^{K}$.
\end{theorem}
\begin{proof}
According to (\ref{eq:mode1_model}), each column of
$\mathbf{Y}_p^{(1)}$ is a linear combination of
the columns of $\mat A_p$. Therefore, we have
$
\operatorname{col}\!\left({\mat Y}_{p}^{(1)}\right)
\subseteq \operatorname{col}(\mat A_p),
$
which means that the column space of the received signal cannot extend
beyond the subspace spanned by the angle factor matrix. Furthermore, if
$
\rank(\mat A_p)=
\rank(\mat G_p)=K,
$
the $K$ angle steering vectors in $\mat A_p$ are linearly
independent, and the $K$  Doppler-delay signatures in
$\mat G_p$ are also linearly independent. Therefore, we have
$
\rank\!\left(\mat A_p\mat G_p^\mathrm{T}\right)=K.
$
% It follows that $\dim\operatorname{col}\!\left(
% {\mat Y}_{p}^{(1)}\right)=K$ and $\dim\operatorname{col}(\mat A_p)=K$.
% Finally, we have
%  $\operatorname{col}\!\left({\mat Y}_{p}^{(1)}\right)
% =\operatorname{col}(\mat A_p)
% =\operatorname{span}(\mat A_p).$
% \end{proof}
It follows that
$\dim\operatorname{col}\!\left(\mat Y_p^{(1)}\right)=K$
and
$\dim\operatorname{col}(\mat A_p)=K$.
Combining these dimensional equalities with the previously established
inclusion
$\operatorname{col}\!\left(\mat Y_p^{(1)}\right)
\subseteq\operatorname{col}(\mat A_p)$,
we conclude that 
$
\operatorname{col}\!\left(\mat Y_p^{(1)}\right)
=
\operatorname{col}(\mat A_p)
=
\operatorname{span}(\mat A_p).
$
\end{proof}

% \begin{lemma}\label{lem:common_angle}
% For a fixed receiver $r$, all noiseless link tensors $\{\ten S_{t,r}^{\rm RA}\}_{t\in\set A}$ share the receive steering matrix $\mat A_r$. If $\rank(\mat A_r)=K$ and $\rank(\mat G_r^{\rm RA})=K$, the noise-free mode-1 column space of $\ten Y_r^{\rm RA}$ is exactly $\operatorname{span}(\mat A_r)$, irrespective of the ranks of $\mat Z_{r,k}^{\rm RA}$.
% \end{lemma}
% \begin{proof}
% Equation (\ref{eq:mode1_model}) gives $\operatorname{col}(\mat Y_{r,(1)}^{\rm RA})\subseteq\operatorname{col}(\mat A_r)$. Since both $\mat A_r$ and $\mat G_r^{\rm RA}$ have rank $K$, their product has rank $K$ and the two column spaces have the same dimension; hence they are equal.
% \end{proof}

\begin{remark}
\textbf{Theorem~\ref{thm:receive_factorization}} reveals the structural basis for the co-frequency received signal, whereas \textbf{Theorem~\ref{thm:common_angle}} further provides a theoretical basis for designing the subsequent signal processing algorithm. Based on the above theorems, the proposed algorithm does not need to explicitly resolve the second and third modes mixed by co-frequency signal superposition, but instead directly retains and processes the first mode, i.e., the angle factor matrix. By further incorporating Theorem~\ref{thm:common_angle}, the corresponding tensor-based signal processing algorithm can be constructed to effectively estimate the target parameters.
\end{remark}

For AP $p$, the sample covariance matrix can be formed as
\begin{equation}
    \label{eq:co_matrix}
\begin{aligned}
\hat{\mat R}_p
&=\frac{1}{MN}\mat Y_{p}^{(1)}
\big(\mat Y_{p}^{(1)}\big)^{\mathrm{H}}.
\end{aligned}
\end{equation}
Let $\mat U_p\in\mathbb C^{L\times K}$ contain the $K$ dominant eigenvectors of $\hat{\mat R}_p$. According to Theorem~\ref{thm:common_angle}, $\mat U_p$ and $\mat A_p$ span the same $K$-dimensional signal subspace. Hence, there exists a nonsingular matrix $\mat T_p\in\mathbb C^{K\times K}$ such that
\begin{equation}
    \label{eq:U}
\mat U_p=\mat A_p\mat T_p.
\end{equation}
% To expose the two-dimensional shift-invariant structure of the UPA, each column of $\mat U_p$ is reshaped into an $N_h\times N_v$ array, and the resulting $K$ arrays are stacked as an $N_h\times N_v\times K$ tensor. This reshaping only restores the physical horizontal--vertical arrangement of the array elements; the subsequent ESPRIT operations are still performed on the matrix $\mat U_p$ through selection matrices.
Thus, we define the horizontal and vertical element selection matrices as
\begin{align}
\mat E_{h,1}&=\begin{bmatrix}\mat I_{N_h-1}&\vect 0_{N_h-1}\end{bmatrix},\label{eq:horizontal_first_element_selector}\\
\mat E_{h,2}&=\begin{bmatrix}\vect 0_{N_h-1}&\mat I_{N_h-1}\end{bmatrix},\label{eq:horizontal_element_selectors}\\
\mat E_{v,1}&=\begin{bmatrix}\mat I_{N_v-1}&\vect 0_{N_v-1}\end{bmatrix},\label{eq:vertical_first_element_selector}\\
\mat E_{v,2}&=\begin{bmatrix}\vect 0_{N_v-1}&\mat I_{N_v-1}\end{bmatrix}.\label{eq:vertical_element_selectors}
\end{align}
Using \eqref{eq:horizontal_first_element_selector},
\eqref{eq:horizontal_element_selectors},
\eqref{eq:vertical_first_element_selector}, and
\eqref{eq:vertical_element_selectors}, we construct the horizontal and
vertical adjacent-subarray selection matrices as
\begin{align}
\mat J_{h,i}&=\mat I_{N_v}\otimes\mat E_{h,i},\quad i\in\{1,2\},\label{eq:horizontal_subarray_selectors}\\
\mat J_{v,i}&=\mat E_{v,i}\otimes\mat I_{N_h},\quad i\in\{1,2\}.\label{eq:vertical_subarray_selectors}
\end{align}
The two pairs of selection matrices extract overlapping subarrays displaced by one element along the horizontal and vertical dimensions, respectively. Recalling \eqref{eq:steering_vector} and using the Kronecker-product identity $(\mat B\otimes\mat C)(\vect x\otimes\vect y)
=(\mat B\vect x)\otimes(\mat C\vect y),$
% \begin{equation}
% (\mat B\otimes\mat C)(\vect x\otimes\vect y)
% =(\mat B\vect x)\otimes(\mat C\vect y),
% \label{eq:kronecker_multiplication}
% \end{equation}
the horizontal subarrays satisfy
\begin{align}
\mat J_{h,2}\vect a_{p,k}(\rho_{p,k},\nu_{p,k})
&=(\mat I_{N_v}\otimes\mat E_{h,2})
(\vect a_v(\rho_{p,k})\otimes\vect a_h(\nu_{p,k}))\notag\\
&=\vect a_v(\rho_{p,k})\otimes(\mat E_{h,2}\vect a_h(\nu_{p,k}))\notag\\
&=e^{j\pi\nu_{p,k}}
\vect a_v(\rho_{p,k})\otimes(\mat E_{h,1}\vect a_h(\nu_{p,k}))\notag\\
&=e^{j\pi\nu_{p,k}}
\mat J_{h,1}\vect a_{p,k}.
\label{eq:horizontal_shift_derivation}
\end{align}
Similarly, the vertical subarrays satisfy
\begin{align}
\mat J_{v,2}\vect a_{p,k}(\rho_{p,k},\nu_{p,k})
&=(\mat E_{v,2}\otimes\mat I_{N_h})
(\vect a_v(\rho_{p,k})\otimes\vect a_h(\nu_{p,k}))\notag\\
&=(\mat E_{v,2}\vect a_v(\rho_{p,k}))\otimes\vect a_h(\nu_{p,k})\notag\\
&=e^{j\pi\rho_{p,k}}
(\mat E_{v,1}\vect a_v(\rho_{p,k}))\otimes\vect a_h(\nu_{p,k})\notag\\
&=e^{j\pi\rho_{p,k}}
\mat J_{v,1}\vect a_{p,k}.
\label{eq:vertical_shift_derivation}
\end{align}
Collecting these identities for all $K$ targets yields
\begin{align}
\mat J_{h,2}\mat A_p&=\mat J_{h,1}\mat A_p\mat\Phi_{h,p},\label{eq:horizontal_matrix_shift}\\
\mat J_{v,2}\mat A_p&=\mat J_{v,1}\mat A_p\mat\Phi_{v,p},\label{eq:vertical_matrix_shift}
\end{align}
where
\begin{align}
\mat\Phi_{h,p}&=\diag\!\left(e^{j\pi\nu_{p,1}},\cdots,e^{j\pi\nu_{p,K}}\right),\label{eq:horizontal_phase_matrix}\\
\mat\Phi_{v,p}&=\diag\!\left(e^{j\pi\rho_{p,1}},\cdots,e^{j\pi\rho_{p,K}}\right).\label{eq:vertical_phase_matrix}
\end{align}
Since $\mat T_p$ is nonsingular, $\mat A_p=\mat U_p\mat T_p^{-1}$.
Substituting $\mat U_p=\mat A_p\mat T_p$ into  \eqref{eq:horizontal_matrix_shift} yields
\begin{align}
\mat J_{h,2}\mat U_p
&=\mat J_{h,2}\mat A_p\mat T_p \notag\\
&=\mat J_{h,1}\mat A_p\mat\Phi_{h,p}\mat T_p \notag\\
&=\mat J_{h,1}\mat U_p\mat T_p^{-1}
\mat\Phi_{h,p}\mat T_p \notag\\
&=\mat J_{h,1}\mat U_p\mat\Psi_{h,p},
\end{align}
where 
 \begin{equation}
\mat\Psi_{h,p}=\mat T_p^{-1}\mat\Phi_{h,p}\mat T_p.
 \end{equation}
Similarly, substituting $\mat U_p=\mat A_p\mat T_p$ into
\eqref{eq:vertical_matrix_shift} gives
\begin{align}
\mat J_{v,2}\mat U_p
&=\mat J_{v,2}\mat A_p\mat T_p \notag\\
&=\mat J_{v,1}\mat A_p\mat\Phi_{v,p}\mat T_p \notag\\
&=\mat J_{v,1}\mat U_p\mat T_p^{-1}
\mat\Phi_{v,p}\mat T_p \notag\\
&=\mat J_{v,1}\mat U_p\mat\Psi_{v,p},
\end{align}
where
\begin{equation}
\mat\Psi_{v,p}=\mat T_p^{-1}\mat\Phi_{v,p}\mat T_p.
\end{equation}
Thus, the horizontal and vertical shift operators are estimated by solving
\begin{align}
&\underset{\mat\Psi_{h,p}}{\operatorname{min}}\quad
\left\|
\mat J_{h,2}\mat U_p-
\mat J_{h,1}\mat U_p\mat\Psi_{h,p}
\right\|_F^2,\\
&\underset{\mat\Psi_{v,p}}{\operatorname{min}}\quad
\left\|
\mat J_{v,2}\mat U_p-
\mat J_{v,1}\mat U_p\mat\Psi_{v,p}
\right\|_F^2.
\end{align}
Their closed-form least-squares solutions are
\begin{align}
\mat\Psi_{h,p}&=(\mat J_{h,1}\mat U_p)^{\dagger}
\mat J_{h,2}\mat U_p, \label{eq:psi_h}\\
\mat\Psi_{v,p}&=(\mat J_{v,1}\mat U_p)^{\dagger}
\mat J_{v,2}\mat U_p. \label{eq:psi_v}
\end{align}
The two shift operators share the same similarity transformation, which preserves the pairing between the horizontal and vertical direction cosines. Specifically, let
\begin{equation}
    \label{eq:evd}
\mat\Psi_{v,p}+\zeta\mat\Psi_{h,p}
=\mat V_p\mat\Lambda_p\mat V_p^{-1},
\end{equation}
where $\zeta=e^{j\pi/4}$ is a fixed non-real mixing coefficient and $\mat V_p=\mat T_p^{-1}$ up to column scaling and a common permutation. By applying eigenvalue decomposition (EVD) to \eqref{eq:evd}, the paired phase estimates can then be obtained from
\begin{align}
    \label{eq:rho}
\hat\rho_{p,k}&=\frac{1}{\pi}\angle\left([
\mat V_p^{-1}\mat\Psi_{v,p}\mat V_p]_{k,k}\right),\\
\hat\nu_{p,k}&=\frac{1}{\pi}\angle\left([
\mat V_p^{-1}\mat\Psi_{h,p}\mat V_p]_{k,k}\right).
\label{eq:nu}
\end{align}
Thus, the angles are recovered as
\begin{align}\label{eq:angle_recovery}
\hat\theta_{p,k}=\arccos(\hat\rho_{p,k}),\quad \hat\phi_{p,k}=\arccos\left(
\frac{\hat\nu_{p,k}}{\sin\hat\theta_{p,k}}\right).
\end{align}

\subsection{Data Association and Information Fusion}
The paired angle estimates are mapped to a global ray direction as
\begin{equation}
\label{eq:ray_direction}
\hat{\vect u}_{p,k}=\mat R_p(\phi_p^{\rm B})
\begin{bmatrix}
\sin\hat\theta_{p,k}\cos\hat\phi_{p,k}\\
\sin\hat\theta_{p,k}\sin\hat\phi_{p,k}\\
\cos\hat\theta_{p,k}
\end{bmatrix}.
\end{equation}
The corresponding half-ray is $\set L_{p,k}=\{\vect s_p+\ell\hat{\vect u}_{p,k}:\ell\geq0\}$. Each AP produces $K$ unlabeled rays. The association stage selects one ray from each AP for each target.
\begin{theorem}
    \label{theorem_ray}
Represent the association at AP $p$ by a permutation $\varsigma_p$, with $\varsigma_1$ fixed as the identity permutation. Let $\boldsymbol{\varsigma}=\{\varsigma_1,\varsigma_2,\cdots,\varsigma_P\}$ denote the collection of permutations across all APs. For a candidate association, the position minimizing the sum of squared perpendicular distances is
\begin{align}\label{eq:ray_closed_form}
\hat{\vect q}_k(\boldsymbol{\varsigma})&=\mat H_k^{-1}\vect h_k,
\end{align}
where
\begin{align}
\mat H_k&=\sum_{p=1}^{P}\left(\mat I_3-\hat{\vect u}_{p,\varsigma_p(k)}
\hat{\vect u}_{p,\varsigma_p(k)}^{\mathrm{T}}\right),\\
\vect h_k&=\sum_{p=1}^{P}\left(\mat I_3-\hat{\vect u}_{p,\varsigma_p(k)}
\hat{\vect u}_{p,\varsigma_p(k)}^{\mathrm{T}}\right)\vect s_p.
\end{align}
\begin{proof}
    See Appendix~\ref{app:ray_closed_form}.
\end{proof}
\end{theorem}
The problem of finding the optimal permutation to obtain the optimal target position $\hat{\mathbf{q}}_k(\boldsymbol{\varsigma})$ can be formulated as follows

\begin{align}\label{eq:ray_assignment}
\hat{\boldsymbol{\varsigma}}=\arg\min_{\boldsymbol{\varsigma}}
\sum_{k=1}^{K}\sum_{p=1}^{P}
\mathcal D\!\left(
\hat{\vect q}_k(\boldsymbol{\varsigma});
\vect s_p,
\hat{\vect u}_{p,\varsigma_p(k)}
\right),
\end{align}
with
\begin{align}
&\mathcal D\!\left(
\hat{\vect q}_k(\boldsymbol{\varsigma});
\vect s_p,
\hat{\vect u}_{p,\varsigma_p(k)}
\right)
= \nonumber\\
&\left\|
\left(
\mat I_3-
\hat{\vect u}_{p,\varsigma_p(k)}
\hat{\vect u}_{p,\varsigma_p(k)}^{\mathrm{T}}
\right)
\left(
\hat{\vect q}_k(\boldsymbol{\varsigma})-\vect s_p
\right)
\right\|_2^2 + \\
&\{[-\hat{\vect u}_{p,\varsigma_p(k)}^{\mathrm{T}}
\left(
\hat{\vect q}_k(\boldsymbol{\varsigma})-\vect s_p
\right)]_{+} +\epsilon\}^2
% \left[
% \max\left\{
% 0,
% -\hat{\vect u}_{p,\varsigma_p(k)}^{\mathrm{T}}
% \left(
% \hat{\vect q}_k(\boldsymbol{\varsigma})-\vect s_p
% \right)
% \right\}
% +\epsilon
% \right]^2 
\times
\mathbb I_{\left\{
\hat{\vect u}_{p,\varsigma_p(k)}^{\mathrm{T}}
\left(
\hat{\vect q}_k(\boldsymbol{\varsigma})-\vect s_p
\right)<0
\right\}}. \nonumber
\end{align}
where $[x]_{+}\triangleq\max\{x,0\}$ is the positive-part operator,
$\mathbb I_{\{\mathcal A\}}$ is the indicator of condition $\mathcal A$,
and $\epsilon>0$ is a constant penalty margin for candidate positions
behind AP $p$.

\begin{algorithm}[!t]
\caption{Co-frequency Cooperative Sensing Algorithm}
\label{alg:resource_localization}
\small
\begin{algorithmic}[1]
% \Require Link tensors $\{\ten Y_{t,p}\}_{t,p\in\set A}$, active AP set
% $\set A$, target number $K$, AP positions $\{\vect s_p\}_{p\in\set A}$,
% and UPA rotation matrices $\{\mat R_p\}_{p\in\set A}$.
% \Ensure Target-position estimates
% $\{\hat{\vect q}_{k}^{\rm RA}\}_{k=1}^{K}$.
\Statex \textbf{Step 1: Single-AP Parameter Estimation}
\For{$p=1,\cdots,P$}
\State Perform the mode-1
unfolding on $\ten Y_p$ to obtain $\mat Y_p^{(1)}$.
\State Compute
$\hat{\mat R}_p$ and collect its $K$ dominant eigenvectors in $\mat U_p$ according to \eqref{eq:co_matrix} and \eqref{eq:U}.
\State Construct $\mathbf{J}_{h,1}$, $\mathbf{J}_{h,2}$, $\mathbf{J}_{v,1}$, $\mathbf{J}_{v,2}$ based on \eqref{eq:horizontal_subarray_selectors} and \eqref{eq:vertical_subarray_selectors}.
\State Estimate the horizontal and vertical shift operators as
$\mat\Psi_{h,p}$ and
$\mat\Psi_{v,p}$ according to \eqref{eq:psi_h} and \eqref{eq:psi_v}.
\State Perform the EVD on 
$\mat\Psi_{v,p}+\zeta\mat\Psi_{h,p}$ according to \eqref{eq:evd}. 
\State Recover the paired
$\{\hat\rho_{p,k},\hat\nu_{p,k}\}_{k=1}^{K}$ with \eqref{eq:rho} and \eqref{eq:nu}.
\State Recover
$\{\hat\theta_{p,k},\hat\phi_{p,k}\}_{k=1}^{K}$ using
\eqref{eq:angle_recovery} and transform each angle pair into the global
ray direction $\hat{\vect u}_{p,k}$ using \eqref{eq:ray_direction}.
\EndFor
\Statex \textbf{Step 2: Data Association and Information Fusion}
\State Fix $\varsigma_1$ as the identity permutation and determine
$\hat{\boldsymbol{\varsigma}}$ by solving \eqref{eq:ray_assignment}.
\For{$k=1,\cdots,K$}
\State Compute $\hat{\vect q}_{k}$ from
\eqref{eq:ray_closed_form} using the associated rays.
\EndFor
\end{algorithmic}
\end{algorithm}

\subsection{Computational Complexity}

The co-frequency cooperative sensing algorithm is summarized in Algorithm~\ref{alg:resource_localization}. In Step~1, each AP constructs the sample covariance matrix and extracts its \(K\) dominant eigenvectors with complexities \(\mathcal O(L^2MN)\) and \(\mathcal O(L^2K)\), respectively. Estimating the two shift operators and pairing their eigenvalues require \(\mathcal O(LK^2+K^3)\) operations. In Step~2, at the CPU, exhaustive association requires
$\mathcal{O}\!\left((K!)^{P-1}PK\right)$ complexity, while greedy
association reduces it to $\mathcal{O}\!\left(PK K!\right)$.

\section{Simulation Results}\label{sec:simulation}
\begin{figure}[!t]
\centering
\includegraphics[width=0.48\textwidth]{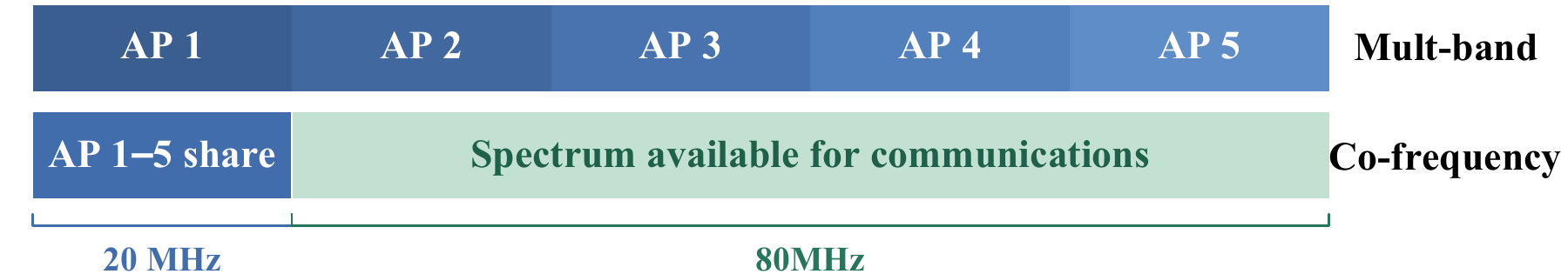}
\caption{Spectrum resource allocation of two paradigms in simulations.}
\label{fig:spectrum_allocation}
\end{figure}
Unless stated otherwise, simulations use $P=5$ APs uniformly deployed on a
$500$-m-radius circle at a height of $30$ m, with their UPAs oriented toward the center. Each AP employs a half-wavelength UPA with $N_v=N_h=8$. The beamforming design and target's number estimation follow the methods in \cite{JunTang,demirhan2025cell}. 
% All APs reuse the same constant-modulus OFDM signal with
% $M=612$ subcarriers and $N=4$ symbols. As illustrated in Fig.~\ref{fig:spectrum_allocation}, the multi-band paradigm requires five orthogonal $20$-MHz bands ($100$~MHz in total), whereas the co-frequency paradigm allows all five APs to share a single $20$-MHz band, freeing $80$~MHz for communications.
As illustrated in Fig.~\ref{fig:spectrum_allocation}, all APs use the same constant-modulus OFDM waveform with $M=612$ subcarriers and $N=4$ symbols, occupying five orthogonal $20$-MHz bands ($100$~MHz in total) in the multi-band paradigm or sharing a single $20$-MHz band in the co-frequency paradigm, thereby freeing $80$~MHz for communications.
 With a carrier frequency of \(4.9\) GHz and a \(30\) kHz subcarrier spacing, the OFDM symbol duration is \(T_s=35.677~\mu\mathrm{s}\) including the cyclic prefix according to the 5G new radio (NR) standard.
% With a carrier frequency of $4.9$~GHz and a $30$ kHz subcarrier spacing, the cyclic prefix results in an OFDM symbol duration of $T_s=35.677~\mu\mathrm{s}$. 
 The total transmit power of all APs in the network is set to $50$ dBm and is equally divided among the APs. We consider $K=3$ UAV targets uniformly distributed within a
$400$-m-radius disk, with altitudes of $50\sim300$~m and a minimum separation
of $15$~m. Their speeds are uniformly distributed between $5$ and
$60$~km/h. The RCS follows a
Swerling-III distribution with mean $0.1~\mathrm{m}^2$ \cite{Bartoletti2015SensorRadar,Song2013SwerlingRCS}. The noise power spectral density is set to \(N_0=-174~\mathrm{dBm/Hz}\).
The monostatic and bistatic path losses, measured in dB, are
respectively given by
\begin{align}
&\mathrm{PL}_{\mathrm M}=103.4+20\lg(f)+40\lg(d)-10\lg(\sigma),
\label{eq:monostatic_path_loss}\\
&\mathrm{PL}_{\mathrm B}=103.4+20\lg(f)+20\lg(d_{\mathrm t})
+20\lg(d_{\mathrm r})-10\lg(\sigma),
\label{eq:bistatic_path_loss}
\end{align}
% \begin{align}
% \mathrm{PL}_{\mathrm M}
% &=103.4+20\lg(f/\mathrm{MHz}) \notag\\
% &\quad+40\lg(d/\mathrm{km})
% -10\lg(\sigma/\mathrm{m}^2),
% \label{eq:monostatic_path_loss}\\
% \mathrm{PL}_{\mathrm B}
% &=103.4+20\lg(f/\mathrm{MHz}) \notag\\
% &\quad+20\lg(d_{\mathrm t}/\mathrm{km})
% +20\lg(d_{\mathrm r}/\mathrm{km})-10\lg(\sigma/\mathrm{m}^2).
% \label{eq:bistatic_path_loss}
% \end{align}
where \(f\) is the carrier frequency in MHz, \(d\) is the monostatic distance in km, \(d_{\mathrm t}\) and \(d_{\mathrm r}\) are the bistatic distances from the transmitter to the target and from the target to the receiver in km, respectively, and \(\sigma\) is the RCS in $\mathrm{m}^2$. Root mean square error (RMSE) is employed as the performance metric. The simulation results are obtained by averaging over 95$\%$ of 1000 independent Monte Carlo trials to mitigate the effect of outliers \cite{ruoyu_zhang,JunTang,Zhang2026CooperativeBistaticISAC}. 
Additionally, following the derivation in \cite{Liu2025CFISAC} for two-dimensional target sensing under the multi-band paradigm, we extend the Cram\'{e}r--Rao lower bound (CRLB) analysis to the three-dimensional scenario as a theoretical performance bound, with the detailed derivation provided in Appendix~\ref{app:crlb}.

\begin{figure*}[!t]
\centering
\subfloat[
\label{fig:power_performance_co_frequency}]{%
\includegraphics[width=0.46\textwidth]{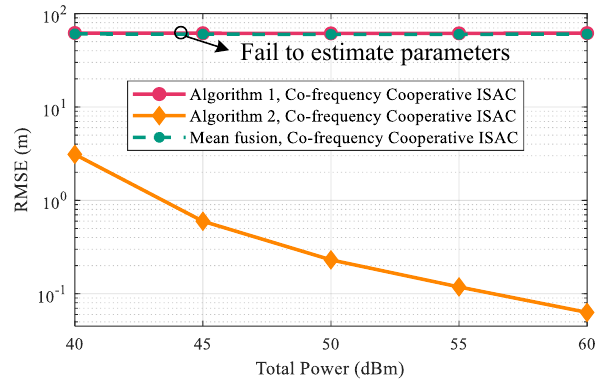}}
\hfil
\subfloat[\label{fig:power_performance_multi-band}]{%
\includegraphics[width=0.46\textwidth]{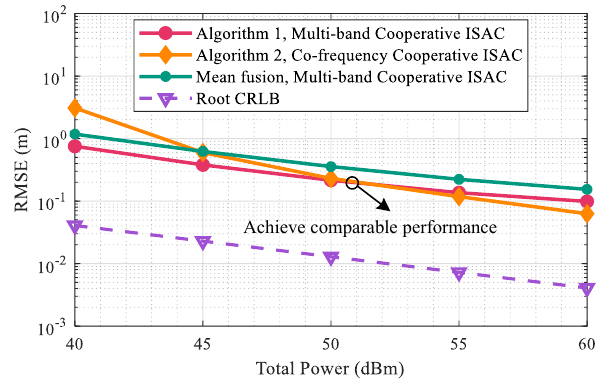}}
\caption{RMSE versus total transmit power for Algorithm~1 and
Mean fusion under (a) co-frequency cooperative ISAC and (b) multi-band
cooperative ISAC.}
\label{fig:power_performance}
\end{figure*}
%\subsection{Impact of the Total Transmit Power}
\textbf{Impact of the Total Transmit Power}: Fig.~\ref{fig:power_performance} shows that the RMSEs of
all evaluated algorithms decrease as the total network transmit power
increases from $40$ to $60$~dBm. The Mean fusion method applies the same MST-based procedure to associate the AP-wise local position estimates and then obtains each target position by averaging the associated estimates \cite{Xu2026FusionSensing}.

As shown in Fig.~\ref{fig:power_performance_co_frequency}, when
Algorithm~1 and Mean fusion are applied directly to the co-frequency
ISAC signals, their RMSEs remain on the order of hundreds
of meters. This result indicates that these methods fail under co-frequency signals because the assumed canonical polyadic tensor structure is disrupted by co-frequency interference. In contrast, Algorithm~2 effectively processes the co-frequency interference and maintains a low 
RMSE in the co-frequency cooperative ISAC paradigm.

Fig.~\ref{fig:power_performance_multi-band} compares the proposed
Algorithm~2 in the co-frequency paradigm with Algorithm~1, Mean fusion,
and the Root CRLB in the multi-band cooperative ISAC paradigm. Although Algorithm 2 in the co-frequency paradigm exhibits a
slightly higher RMSE than Algorithm~1 and Mean fusion in the multi-band paradigm at low
power levels, its RMSE decreases more rapidly as the total transmit
power increases. The proposed algorithm achieves accuracy
comparable to Algorithm 1 at 50 dBm, outperforms both
multi-band methods at higher power levels and approaches the Root CRLB most closely, while requiring
only $\frac{1}{P}$ of their total sensing bandwidth.

% Algorithm~2
% achieves positioning accuracy close to that of Algorithm~1 operating
% with orthogonal frequency resources, and both results approach the
% Root-CRLB. These results show that
% Algorithm~2 supports co-frequency cooperative sensing without the
% bandwidth allocation required by the multi-band architecture while
% retaining comparable positioning accuracy.
%\subsection{Cumulative Distribution of the Positioning Error}
\textbf{Cumulative Distribution of the Positioning Error}:
\begin{figure}[!t]
\centering
\includegraphics[width=0.9\columnwidth]{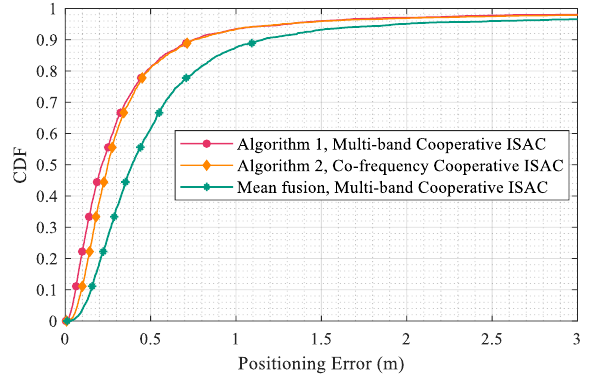}
\caption{CDF of the positioning error.}
\label{fig:cdf}
\end{figure}
In addition to the RMSE, we evaluate the positioning reliability of
each algorithm using the empirical cumulative distribution function
(CDF) of the positioning error. As shown in Fig.~\ref{fig:cdf}, a higher CDF
value at a given error threshold indicates a higher probability of
satisfying the corresponding positioning-accuracy requirement. A
steeper curve indicates a more concentrated error distribution and
more stable positioning performance, while a shorter tail indicates a
lower probability of large-error events. The CDF curve of Algorithm~2
in the co-frequency paradigm is close to that of Algorithm~1 in the multi-band paradigm, showing that
Algorithm~2 achieves comparable positioning accuracy and reliability
while utilizing less sensing bandwidth. In contrast, the curve of Mean
fusion in the multi-band paradigm lies farther to the right and has a longer tail, indicating
larger positioning errors and a higher probability of large-error
events.
%\subsection{Impact of the number of targets}

\textbf{Impact of the Number of Targets}:
\begin{figure}[!t]
\centering
\includegraphics[width=0.9\columnwidth]{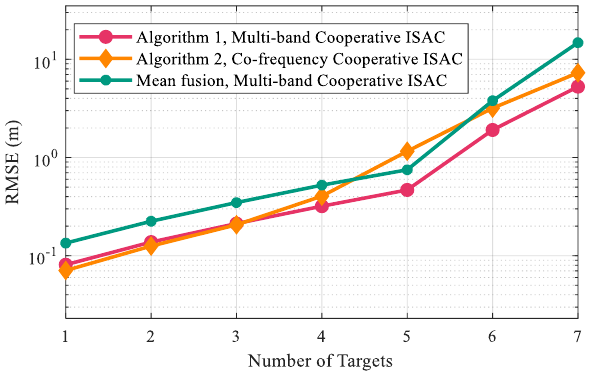}
\caption{RMSE versus the number of targets.}
\label{fig:target_num}
\end{figure}
Fig.~\ref{fig:target_num} evaluates the impact of the number of targets on the sensing accuracy. As the number of targets increases, the RMSEs of all algorithms
increase. When the number of targets ranges from one to three, the RMSE
of Algorithm~2 in the co-frequency paradigm remains close to that of Algorithm~1 in the multi-band paradigm. Starting from four
targets, the error curve of Algorithm~2 becomes noticeably steeper
because a larger number of targets increases the likelihood of
eigenvalue-pairing and data-association errors. The error curves of
Algorithm~1 and Mean fusion also become steeper from five targets
onward, indicating that multi-band cooperative sensing is also
limited by target resolvability.
Overall, Algorithm~2 achieves performance close to that of Algorithm~1 while allowing all APs to share the same frequency band.
%\subsection{Impact of the Residual Self-interference Coefficient}

\textbf{Impact of the Residual Self-interference Coefficient}:
\begin{figure}[!t]
\centering
\includegraphics[width=0.8\columnwidth]{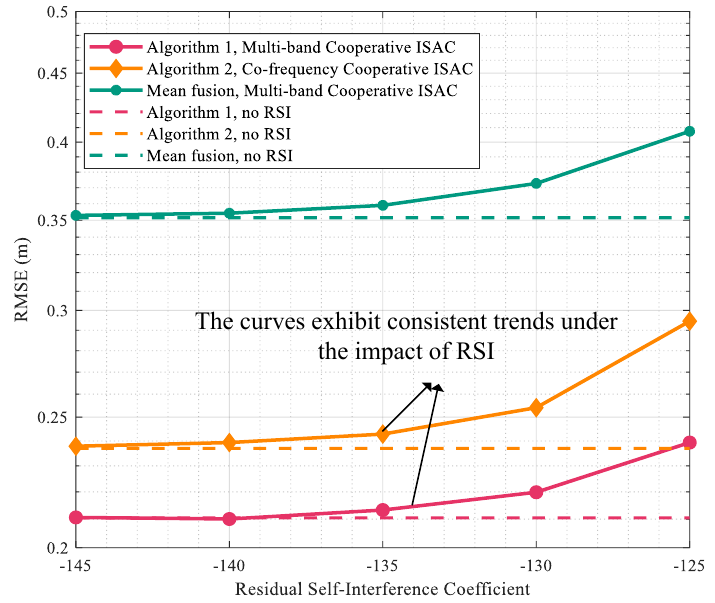}
\caption{RMSE versus the RSI coefficient.}
\label{fig:rsi_performance}
\end{figure}
Self-interference is a critical challenge in cooperative ISAC \cite{Zhang2026FullDuplexISAC}.
Although self-interference cancellation techniques have been extensively investigated, perfect cancellation
remains difficult to achieve in cooperative ISAC systems. To evaluate
the robustness of the proposed scheme, we analyze the impact of
residual self-interference (RSI) on sensing performance. Following the RSI models in
\cite{Wang2015RSI,Sohaib2018RSI,Park2020RSI,Li2017RSI}, the residual
self-interference at AP $p$ is modeled as a zero-mean circularly
symmetric complex Gaussian random vector independent of the
signals and noise, i.e.,
$
\vect i_{p,m,n}^{\rm RSI}
\sim
\mathcal{CN}\!\left(
\vect 0,\rho_{\rm SI}P_{t,p}\mat I_L
\right),
$
where $P_{t,p}$ is the transmit power of AP $p$, and
$\rho_{\rm SI}= \frac{P_{{\rm RSI},p}}{P_{t,p}}$ is the RSI coefficient.
% Following the models in\cite{Wang2015RSI,Sohaib2018RSI,Park2020RSI,Li2017RSI},
% the RSI at AP $p$ is assumed to be a
% zero-mean Gaussian variable independent of the signals and noise.
% \begin{equation}
% \vect i_{p,m,n}^{\rm RSI}\sim
% \mathcal{CN}\!\left(\vect 0,\sigma_{{\rm RSI},p}^{2}\mat I_L\right),
% \qquad
% \sigma_{{\rm RSI},p}^{2}=\rho_{\rm SI}P_{t,p},
% \end{equation}
% where $P_{t,p}$ is the transmit power of AP $p$ and
% $\rho_{\rm SI}\triangleq P_{{\rm RSI},p}/P_{t,p}$ is the RSI
% coefficient. 
As shown in Fig.~\ref{fig:rsi_performance}, the RMSEs of all algorithms increase with the RSI coefficient. At low RSI levels, the solid curves
remain close to their no RSI dashed counterparts, whereas
the gaps widen as the RSI coefficient increases. Algorithm~2 exhibits
an RMSE growth trend similar to those of Algorithm~1 and Mean fusion in the multi-band cooperative ISAC paradigm,
indicating comparable robustness against RSI in the co-frequency
cooperative ISAC paradigm.
%\subsection{Impact of the NLoS Scattering}

\textbf{Impact of the NLoS Scattering}:
\begin{figure}[!t]
\centering
\includegraphics[width=0.8\columnwidth]{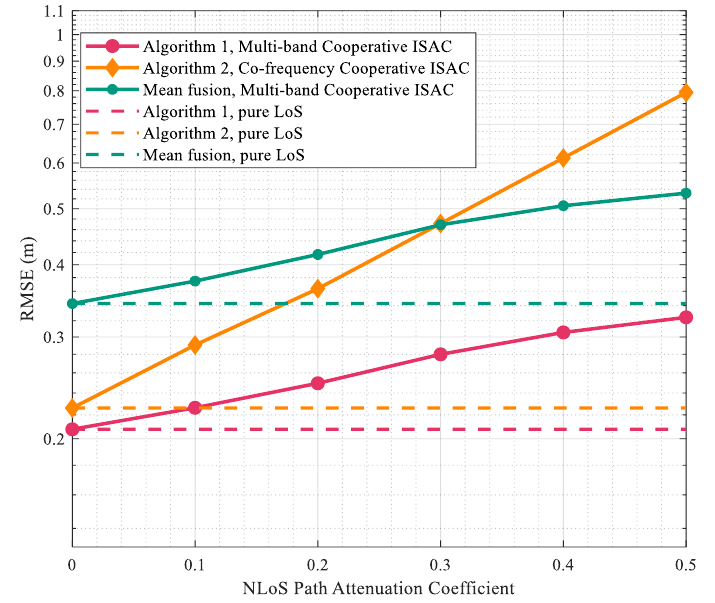}
\caption{RMSE versus the NLoS coefficient.}
\label{fig:nlos_performance}
\end{figure}
Following \cite{11622501,zhenkunzhang,Pucci2025CooperativeML}, this paper focuses on the LoS propagation scenario.
Nevertheless, to evaluate the robustness of the proposed method against NLoS scattering, we further introduce randomly distributed scatterers into the sensing area \cite{zihuanwang}. In addition to the LoS channel components in \eqref{eq:ac_discrete_channel} and \eqref{eq:ra_discrete_channel}, the monostatic
and bistatic NLoS channel components are respectively modeled as
\begin{align}
\widetilde{\mat G}_{p,m,n}^{\rm M}
={}&\sum_{z=1}^{Z}\widetilde\beta_{p,z}
\sqrt{\mathrm{PL}_{\rm M}}\,
\vect a_p\!\left(\widetilde\rho_{p,z}^{r},
\widetilde\nu_{p,z}^{r}\right)
\vect a_p^{\mathrm{H}}\!\left(\widetilde\rho_{p,z}^{t},
\widetilde\nu_{p,z}^{t}\right)\notag\\
&\times e^{-j2\pi m\Delta f\widetilde\tau_{p,z}}
e^{j2\pi\widetilde f_{p,z}^{d}nT_s},
\label{eq:nlos_monostatic_channel}
\end{align}
and
\begin{align}
\widetilde{\mat G}_{p,q,m,n}^{\rm B}
={}&\sum_{z=1}^{Z}\widetilde\beta_{p,q,z}
\sqrt{\mathrm{PL}_{\rm B}}\,
\vect a_p\!\left(\widetilde\rho_{p,z}^{r},
\widetilde\nu_{p,z}^{r}\right)
\vect a_q^{\mathrm{H}}\!\left(\widetilde\rho_{q,z}^{t},
\widetilde\nu_{q,z}^{t}\right)\notag\\
&\times e^{-j2\pi m\Delta f\Delta\widetilde\tau_{p,q,z}}
e^{j2\pi\Delta\widetilde f_{p,q,z}^{d}nT_s},
\label{eq:nlos_bistatic_channel}
\end{align}
where 
$\widetilde\beta_{p,z},\widetilde\beta_{p,q,z}\sim
\mathcal{CN}(0,\widetilde\chi^2)$ are the complex reflection
coefficients of the $z$th NLoS path and $\widetilde\chi^2$ is the clutter variance. The parameters
$\widetilde\tau_{p,z}$, $\Delta\widetilde\tau_{p,q,z}$,
$\widetilde f_{p,z}^{d}$, and $\Delta\widetilde f_{p,q,z}^{d}$ denote
the corresponding NLoS delays and Doppler shifts. We set the number of NLoS paths to $Z=3$ and randomly distribute the corresponding scatterers within the sensing area.

As shown in Fig.~\ref{fig:nlos_performance}, the RMSEs of all algorithms increase as the NLoS coefficient increases, and the performance gap relative to the pure-LoS case becomes progressively larger. The RMSEs of Algorithm~1 and Mean fusion increase gradually,
indicating that the multi-band ISAC paradigm can better distinguish target
echoes from scattering components. Algorithm~2 remains close to
Algorithm~1 under weak NLoS scattering. As the NLoS components become
stronger, however, the additional scattering paths increase the
likelihood of parameter estimation and data association errors,
thereby degrading its sensing performance. Overall, we admit that the co-frequency paradigm maintains effective sensing performance under weak
to moderate NLoS scattering but is more sensitive to strong NLoS
multipath.
% \begin{table}[!t]
% \centering 
% \small
% \caption{Average runtime of the proposed scheme and benchmark}
% \label{tab:runtime}
% \resizebox{\columnwidth}{!}{%
% \begin{tabular}{ccc}
% \toprule
% \small
% Stage & Multi-band (s) & Co-frequency (s) \\
% \midrule
% Total algorithm        & 2.727    & \textbf{0.066}    \\
% All-AP estimation      & 2.718    & \textbf{0.016}   \\
%     Data association and information fusion & \textbf{0.009} & 0.050   \\
% \bottomrule
% \end{tabular}%
% }
% \end{table}

\begin{table}[!t]
\centering 
\small
\caption{Average runtime of two paradigms}
\label{tab:runtime}
\resizebox{\columnwidth}{!}{%
\begin{tabular}{ccc}
\toprule
\small
Stage & Multi-band (s) & Co-frequency (s) \\
\midrule
Total algorithm        & 0.553    & \textbf{0.053}    \\
Average single-AP estimation      & 0.544    & \textbf{0.003}   \\
    Data association and information fusion & \textbf{0.009} & 0.050   \\
\bottomrule
\end{tabular}%
}
\end{table}
%\subsection{Algorithm Running Time Evaluation}

\textbf{Algorithm Running Time Evaluation}:
Table~\ref{tab:runtime} compares the average runtime of Algorithm 1 in the multi-band paradigm and Algorithm 2 in the co-frequency paradigm. They are implemented in MATLAB R2024b and executed on an AMD Ryzen 9 9950X 16-Core Processor. Due to co-frequency interference, the co-frequency paradigm requires more complicated data association and information fusion, resulting in a higher computational cost than the multi-band paradigm at this stage. However, it achieves lower runtimes for the single-AP estimation stage, benefiting from the exploitation of the received signal structure and the tailored tensor-based processing design. Specifically, the received signal structure preserves the common
receive-angle information despite the mixed delay and Doppler
components. The tailored tensor-based processing design exploits
this structure, requiring two
eigenvalue decompositions: one for signal-subspace extraction and
the other for angle pairing. Ultimately, the overall processing chain of the co-frequency paradigm runs significantly faster than that of the multi-band paradigm.

%\subsection{Radar Chart Analysis}
\textbf{Radar Chart Analysis}:
\begin{figure}[!t]
\centering
\includegraphics[width=0.9 \columnwidth]{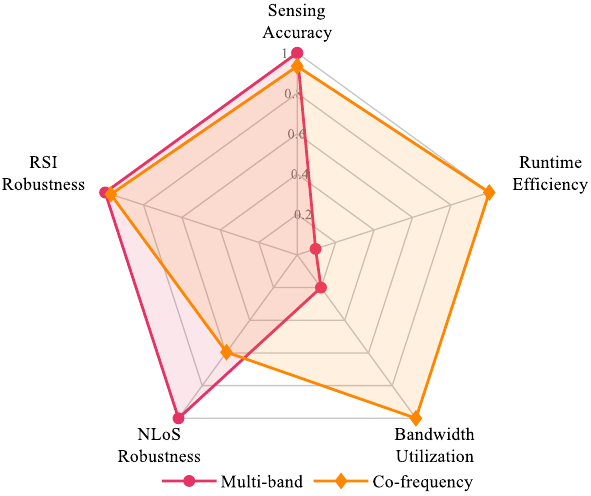}
\caption{Radar-chart comparison of the multi-band and co-frequency paradigms in terms of normalized sensing accuracy, runtime efficiency, bandwidth utilization, NLoS robustness, and RSI robustness.}
\label{fig:radar_comparison}
\end{figure}
% As shown in Fig.~\ref{fig:power_performance}, as the total network transmit power increases from $40$ to $60$~dBm, the RMSEs of all schemes decrease. 
% Fig.~\ref{fig:power_performance} shows that the RMSEs of all schemes decrease as the total network transmit power increases from $40$ to $60$~dBm. The proposed scheme achieves the most significant improvement. 
% Although the proposed co-frequency scheme exhibits a slightly higher RMSE than the multi-band benchmarks at low power levels, its RMSE decreases more rapidly as the transmit power increases.
% Although the proposed co-frequency scheme is less accurate than multi-band benchmarks at low power, its RMSE decreases more rapidly.
%  The proposed scheme achieves accuracy comparable to Benchmark~1 at $50$~dBm and outperforms both multi-band benchmarks at higher power levels, while requiring only $1/P$ of their total sensing bandwidth.
% Fig.~\ref{fig:radar_comparison} summarizes the three normalized performance
% dimensions at $50$~dBm. Benchmark~1 occupies five times the sensing spectrum
% of the proposed scheme, giving normalized spectrum-utilization scores of
% $0.2$ and $1$, respectively. Although Benchmark~1 has a slightly higher
% accuracy score, the proposed method combines comparable accuracy with a much
% higher runtime-efficiency score and therefore covers a substantially larger
% area in the radar chart.
Fig.~\ref{fig:radar_comparison} compares the multi-band paradigm and the co-frequency paradigm
in terms of sensing accuracy, runtime efficiency, bandwidth
utilization, NLoS robustness, and RSI robustness. To facilitate a fair comparison, all metrics are normalized such that
larger values indicate better performance. For sensing RMSE, runtime,
sensing bandwidth, and the relative RMSE changes caused by NLoS and RSI,
the smaller value across the two algorithms is divided by each
algorithm's corresponding value. Thus, the better-performing algorithm
receives a score of 1, while the other receives a proportionally
smaller score.
% To facilitate a fair comparison, all metrics are normalized such that a larger value represents better performance. 
The co-frequency paradigm covers a larger area in the radar chart, indicating a better overall performance balance across the five metrics. Specifically, the multi-band paradigm provides advantages in sensing accuracy, RSI
robustness and NLoS robustness, but requires multiple orthogonal frequency bands for different APs and a computationally expensive canonical polyadic decomposition algorithm. In contrast, the co-frequency paradigm achieves similar sensing accuracy and RSI robustness while providing significantly
higher bandwidth utilization and runtime efficiency. However, we acknowledge that the co-frequency paradigm is more sensitive to severe NLoS propagation. Nevertheless, its overall performance remains acceptable, and its comprehensive performance surpasses that of the multi-band paradigm.

% We evaluate the computational runtime of the complete processing chains at a
% total transmit power of $50$~dBm. The reference method performs link-wise
% parameter estimation followed by multi-AP clustering and position fusion,
% whereas the proposed method applies receive-mode estimation and global-ray
% association to the co-frequency observations. All results in
% Table~\ref{tab:runtime} are averages over five recorded runs in the same
% MATLAB environment. The stages were instrumented independently and their
% reported times are therefore not intended to be added together. The last
% column is defined as $T_{\rm prop}/T_{\rm ref}$.

% The proposed processing chain requires $1.1145$~s in total, corresponding to
% $23.16\%$ of the reference runtime, or a $76.84\%$ reduction. The largest
% savings arise in parameter estimation: the single-AP and all-AP estimation
% stages require only $0.60\%$ and $0.58\%$ of their reference times,
% respectively. This reduction is consistent with estimating the common receive
% subspace directly instead of resolving every link-wise delay--Doppler tensor.
% The clustering/association stage is the only component with increased cost,
% because the proposed method must establish cross-AP ray correspondences; its
% runtime is $11.913$ times that of the reference clustering stage. Nevertheless,
% this additional cost remains small compared with the estimation savings, so
% the complete proposed chain is approximately $4.32$ times faster.

\section{Conclusion}\label{sec:conclusion}
This paper investigated cooperative sensing under multi-band and co-frequency ISAC paradigms. In the multi-band paradigm, orthogonal frequency resources preserve the canonical polyadic structure of the AP-wise sensing tensors, enabling local tensor-based parameter estimation followed by data association and information fusion, at the cost of spectrum consumption that scales with the number of cooperating APs. To avoid this scaling, we advocated a co-frequency paradigm in which all APs reuse the same frequency band.  By exploiting the special structure of the received signal, a tensor-based signal processing method was proposed for single-AP parameter estimation and a co-frequency data association and information fusion method was developed. Simulation results demonstrated that the proposed co-frequency paradigm achieves comparable sensing accuracy and robustness with lower spectrum consumption and computational overhead than the multi-band paradigm.

\appendices
\section{Proof of Theorem \ref{theorem_ray}}
\label{app:ray_closed_form}
For a fixed candidate association $\boldsymbol{\varsigma}$ and target $k$, define the
displacement from AP $p$ to the candidate position $\vect q$ as
\begin{equation}
\vect{\varpi}_{p,k}(\vect q)\triangleq\vect q-\vect s_p.
\label{eq:ray_displacement_appendix}
\end{equation}
Because $\hat{\vect u}_{p,\varsigma_p(k)}$ is a unit-norm direction vector, the
projection of $\vect{\varpi}_{p,k}(\vect q)$ onto the associated ray direction is
\begin{align}
\operatorname{Proj}_{\hat{\vect u}_{p,\varsigma_p(k)}}
\!\left(\vect{\varpi}_{p,k}(\vect q)\right)
&=\left(\hat{\vect u}_{p,\varsigma_p(k)}^{\mathrm{T}}
\vect{\varpi}_{p,k}(\vect q)\right)
\hat{\vect u}_{p,\varsigma_p(k)}\notag\\
&=\hat{\vect u}_{p,\varsigma_p(k)}
\hat{\vect u}_{p,\varsigma_p(k)}^{\mathrm{T}}
\vect{\varpi}_{p,k}(\vect q).
\label{eq:ray_parallel_projection_appendix}
\end{align}
Therefore, the component orthogonal to this direction is expressed as
\begin{align}
\vect e_{p,k}(\vect q;\boldsymbol{\varsigma})
&=\vect{\varpi}_{p,k}(\vect q)
-\operatorname{Proj}_{\hat{\vect u}_{p,\varsigma_p(k)}}
\!\left(\vect{\varpi}_{p,k}(\vect q)\right)\notag\\
&=\left(\mat I-\hat{\vect u}_{p,\varsigma_p(k)}
\hat{\vect u}_{p,\varsigma_p(k)}^{\mathrm{T}}\right)
(\vect q-\vect s_p)\notag\\
&=\mat P_{p,k}^{\perp}(\boldsymbol{\varsigma})(\vect q-\vect s_p),
\label{eq:ray_orthogonal_error_appendix}
\end{align}
where the orthogonal projection matrix is expressed as 
\begin{equation}
\mat P_{p,k}^{\perp}(\boldsymbol{\varsigma})
\triangleq\mat I-\hat{\vect u}_{p,\varsigma_p(k)}
\hat{\vect u}_{p,\varsigma_p(k)}^{\mathrm{T}}.
\label{eq:ray_projection_matrix_appendix}
\end{equation}
Since the direction vector has unit norm, \eqref{eq:ray_projection_matrix_appendix} is symmetric and
idempotent, i.e.,
\begin{equation}
\left(\mat P_{p,k}^{\perp}\right)^{\mathrm{T}}
=\mat P_{p,k}^{\perp},\quad
\left(\mat P_{p,k}^{\perp}\right)^2
=\mat P_{p,k}^{\perp}.
\label{eq:ray_projection_properties_appendix}
\end{equation}
The $\ell_2$ norm of \eqref{eq:ray_orthogonal_error_appendix} is the perpendicular
distance from $\vect q$ to the supporting line of the associated ray. Therefore,
recalling the properties in \eqref{eq:ray_projection_properties_appendix},
the position estimation problem for target $k$ is expressed as
\begin{align}
    \underset{\mathbf{q}}{\min}&\ J_k\left(\vect q;\boldsymbol{\varsigma}\right)  \\
J_k(\vect q;\boldsymbol{\varsigma})
&=\sum_{p=1}^{P}
\left\|\vect e_{p,k}(\vect q;\boldsymbol{\varsigma})\right\|_2^2\notag\\
&=\sum_{p=1}^{P}(\vect q-\vect s_p)^{\mathrm{T}}
\left(\mat P_{p,k}^{\perp}\right)^{\mathrm{T}}
\mat P_{p,k}^{\perp}(\vect q-\vect s_p)\notag\\
&=\sum_{p=1}^{P}(\vect q-\vect s_p)^{\mathrm{T}}
\mat P_{p,k}^{\perp}(\vect q-\vect s_p).
\label{eq:ray_ls_objective_appendix}
\end{align}
Differentiating
\eqref{eq:ray_ls_objective_appendix} with respect to $\vect q$ gives
\begin{align}
\nabla_{\vect q}J_k(\vect q;\boldsymbol{\varsigma})
&=2\sum_{p=1}^{P}\mat P_{p,k}^{\perp}(\boldsymbol{\varsigma})
(\vect q-\vect s_p)\notag\\
&=2\left(\sum_{p=1}^{P}\mat P_{p,k}^{\perp}(\boldsymbol{\varsigma})\right)
\vect q
-2\sum_{p=1}^{P}\mat P_{p,k}^{\perp}(\boldsymbol{\varsigma})\vect s_p.
\label{eq:ray_ls_gradient_appendix}
\end{align}
Setting this gradient to zero yields
\begin{equation}
\left(\sum_{p=1}^{P}\mat P_{p,k}^{\perp}(\boldsymbol{\varsigma})\right)
\vect q
=\sum_{p=1}^{P}\mat P_{p,k}^{\perp}(\boldsymbol{\varsigma})\vect s_p.
\label{eq:ray_normal_equation_expanded_appendix}
\end{equation}
Using
\begin{align}
\mat H_k
&\triangleq\sum_{p=1}^{P}\mat P_{p,k}^{\perp}(\boldsymbol{\varsigma})
=\sum_{p=1}^{P}\left(\mat I-\hat{\vect u}_{p,\varsigma_p(k)}
\hat{\vect u}_{p,\varsigma_p(k)}^{\mathrm{T}}\right),\\
\vect h_k
&\triangleq\sum_{p=1}^{P}\mat P_{p,k}^{\perp}(\boldsymbol{\varsigma})\vect s_p
=\sum_{p=1}^{P}\left(\mat I-\hat{\vect u}_{p,\varsigma_p(k)}
\hat{\vect u}_{p,\varsigma_p(k)}^{\mathrm{T}}\right)\vect s_p,
\label{eq:ray_normal_terms_appendix}
\end{align}
\eqref{eq:ray_normal_equation_expanded_appendix} can be rewritten as $\mat H_k\vect q=\vect h_k$.
%  Each
% $\mat P_{p,k}^{\perp}$ is positive semidefinite, so the objective is convex.
% When the associated rays provide nondegenerate geometry, $\mat H_k$ is
% nonsingular and the unique minimizer is $\mat H_k^{-1}\vect h_k$. For the
% general case, the Moore--Penrose pseudoinverse gives the minimum-norm
% least-squares minimizer.
 Consequently, $\hat{\vect q}_k(\boldsymbol{\varsigma})=\mat H_k^{-1}\vect h_k$, which proves \eqref{eq:ray_closed_form}.
% \begin{equation}
% \hat{\vect q}_k(\boldsymbol{\varsigma})=\mat H_k^{\dagger}\vect h_k,
% \end{equation}
% which proves \eqref{eq:ray_closed_form}.
\section{Derivation of the Cramér--Rao Lower Bound}\label{app:crlb}
For target $k$, we define a parameter vector to collect the vertical and horizontal angles in the global coordinate system, the delay and the Doppler frequency shift as $
\mathbf{\Xi }_k=\left[ \theta_{1,k}^g,\cdots ,\theta _{P,k}^g,\phi _{1,k}^g,\cdots ,\phi _{P,k}^g,\tau _{1,k},\cdots ,\tau _{P,k},f_{1,k},\cdots ,f_{P,k} \right]
$. Assuming that the channels between the APs and the target \(k\) are independent and identically distributed (i.i.d.) \cite{Liu2025CFISAC,11622501}, the ISAC echo signal received at AP \(p\) is expressed as
\begin{align}
y_{p,k}&=\sum_{h,v,m,n}{\beta _{p,k}}e^{j2\pi f_{p,k}nT_s}e^{-j2\pi m\Delta f\tau _{p,k}}\\
&\quad\times e^{j\frac{2\pi}{\lambda}d\left( h\sin \theta _{p,k}^g\cos \phi _{p,k}^g+v\cos \theta _{p,k}^g \right)} + n_{p,k}, \nonumber
\end{align}
where $n_{p,k}\backsim \mathcal{C}\mathcal{N}\left( 0,\sigma _{n}^{2} \right)$. Thus, the probability density function (PDF) of \(\mathbf{\Xi}_k\) is expressed as
\begin{align}
f\left( \mathbf{y;\Xi }_k \right) =\frac{1}{\left( 2\pi \sigma _{n}^{2} \right) ^{P/2}}e^{-\frac{1}{2\sigma _{n}^{2}}\sum_{p=1}^P{\left| y_{p,k}-\sum_{v,h,m,n}{s_{p,k,v,h,m,n}} \right|}^2},
\end{align}
where 
$s_{p,k,v,h,m,n}=\beta_{p,k}e^{j2\pi f_{p,k}nT_s}
e^{-j2\pi m\Delta f\tau_{p,k}}
\times e^{j\frac{2\pi}{\lambda}d[h\sin\theta_{p,k}^g\cos\phi_{p,k}^g
+v\cos\theta_{p,k}^g]}$.
% \begin{align}s_{p,k,v,h,m,n}=\beta_{p,k}e^{j2\pi f_{p,k}nT_s}
% e^{-j2\pi m\Delta f\tau_{p,k}}
% \times e^{j\kappa[h\sin\theta_{p,k}^g\cos\phi_{p,k}^g
% +v\cos\theta_{p,k}^g]}.
% \end{align}
 The log-likelihood function of \(\mathbf{\Xi}_k\) is
\begin{align}
    \label{eq:fim}
 f_{ln}\left(\mathbf y;\mathbf{\Xi}_k\right)
=&-P\ln\left(\pi\sigma_n^2\right)
\\ & -\frac{1}{\sigma_n^2}
\sum_{p=1}^{P}
\left|
y_{p,k}
-\sum_{v,h,m,n}
s_{p,k,v,h,m,n}
\right|^2.
\end{align}
Using \eqref{eq:fim} and the definition of the Fisher information matrix (FIM), we obtain
% From \eqref{eq:fim}, the definition of the Fisher information matrix (FIM), the FIM for \(\mathbf{\Xi}_k\) is expressed as
\begin{align}
\mathbf{F}_k=\left[ \begin{matrix}
	\mathbf{A}&		\mathbf{B}&		\mathbf{C}&		\mathbf{D}\\
	\mathbf{B}&		\mathbf{E}&		\mathbf{F}&		\mathbf{G}\\
	\mathbf{C}&		\mathbf{F}&		\mathbf{H}&		\mathbf{I}\\
	\mathbf{D}&		\mathbf{G}&		\mathbf{I}&		\mathbf{J}\\
\end{matrix} \right] ,
\end{align}
where $\mathbf{A}, \mathbf{B}, \mathbf{C}, \mathbf{D}, \mathbf{E}, \mathbf{F}, \mathbf{G}, \mathbf{H}, \mathbf{I}, \mathbf{J}$ are the diagonal submatrices of the FIM. They are given by
\begin{flalign}
&\mathbf{A}_{p,p}=\frac{4\left| \beta _{p,k} \right|^2\pi ^2d^2LMN}{3\sigma _{n}^{2}\lambda ^2}
\Bigl[\left( N_h-1 \right)\left( 2N_h-1 \right)\eta ^2 &&\notag\\
&-3\left( N_h-1 \right)\left( N_v-1 \right)\eta\kappa
+\left( N_v-1 \right)\left( 2N_v-1 \right)\kappa ^2\Bigr], &&
\end{flalign}
\begin{flalign}
&\mathbf{B}_{p,p}=-\frac{2\left| \beta _{p,k} \right|^2\pi ^2d^2LMN}{3\sigma _{n}^{2}\lambda ^2}
\Bigl[2\left( N_h-1 \right)\left( 2N_h-1 \right)\eta\xi &&\notag\\
&-3\left( N_h-1 \right)\left( N_v-1 \right)\kappa\xi\Bigr], &&
\end{flalign}
\begin{flalign}
&\mathbf{C}_{p,p}=-\frac{2\left| \beta _{p,k} \right|^2\pi ^2d\Delta fLMN\left( M-1 \right)}{\sigma _{n}^{2}\lambda} &&\notag\\
&\times\Bigl[\left( N_h-1 \right)\eta-\left( N_v-1 \right)\kappa\Bigr],  &&
\end{flalign}
\begin{flalign}
&\mathbf{D}_{p,p}=\frac{2\left| \beta _{p,k} \right|^2\pi ^2dT_sLMN\left( N-1 \right) \left[ \left( N_h-1 \right) \eta -\left( N_v-1 \right) \kappa \right]}{\sigma _{n}^{2}\lambda},  &&
\end{flalign}
\begin{flalign}
&\mathbf{E}_{p,p}=\frac{4\left| \beta _{p,k} \right|^2\pi ^2d^2LMN\left( N_h-1 \right) \left( 2N_h-1 \right) \xi ^2}{3\sigma _{n}^{2}\lambda ^2},  &&
\end{flalign}
\begin{flalign}
&\mathbf{F}_{p,p}=\frac{2\left| \beta _{p,k} \right|^2\pi ^2d\Delta fLM\left( M-1 \right) N\left( N_h-1 \right) \xi}{\sigma _{n}^{2}\lambda},  &&
\end{flalign}
\begin{flalign}
&\mathbf{G}_{p,p}=-\frac{2\left| \beta _{p,k} \right|^2\pi ^2dT_sN\left( N-1 \right) ML\left( N_h-1 \right) \xi}{\sigma _{n}^{2}\lambda},  &&
\end{flalign}

\begin{flalign}
&\mathbf{H}_{p,p}=\frac{2\left| \beta _{p,k} \right|^2\pi ^2\Delta f^2LNM\left( M-1 \right) \left( 2M-1 \right)}{3\sigma _{n}^{2}},  &&
\end{flalign}
\begin{flalign}
&\mathbf{I}_{p,p}=-\frac{2\left| \beta _{p,k} \right|^2\pi ^2\Delta fT_sLM\left( M-1 \right) N\left( N-1 \right)}{\sigma _{n}^{2}},  &&
\end{flalign}
\begin{flalign}
&\mathbf{J}_{p,p}=\frac{4\left| \beta _{p,k} \right|^2\pi ^2T_{s}^{2}LMN\left( N-1 \right) \left( 2N-1 \right)}{3\sigma _{n}^{2}}, &&
\end{flalign}
where $\eta =\cos \theta _{p,k}^g\cos \phi _{p,k}^g$, $\kappa =\sin \theta _{p,k}^g$, and $\xi =\sin \theta _{p,k}^g\sin \phi _{p,k}^g$.
Let $\vect{\varpi}_{p,k}=\vect q_k-\vect s_p=[\Delta x,\Delta y,\Delta z]^{\mathrm{T}}$, $r=\|\vect{\varpi}_{p,k}\|_2$, and $r_h=(\Delta x^2+\Delta y^2)^{1/2}$. The global elevation is $\theta=\operatorname{artan}(r_h,\Delta z)$ and the global azimuth is $\phi=\operatorname{artan}(\Delta y,\Delta x)$. Their position gradients are
\begin{align}
\nabla_{\vect q}\tau&=\frac{2}{cr}
\begin{bmatrix}\Delta x&\Delta y&\Delta z\end{bmatrix}^{\mathrm{T}},\\
\nabla_{\vect q}\theta&=
\begin{bmatrix}
\frac{\Delta x\Delta z}{r_hr^2}&
\frac{\Delta y\Delta z}{r_hr^2}&
-\frac{r_h}{r^2}
\end{bmatrix}^{\mathrm{T}},\\
\nabla_{\vect q}\phi&=
\begin{bmatrix}-\frac{\Delta y}{r_h^2}&\frac{\Delta x}{r_h^2}&0\end{bmatrix}^{\mathrm{T}},\\
\nabla_{\vect q}f&=\frac{2}{\lambda}\left(
\frac{\vect v_k^{\mathrm{T}}}{r}
-\frac{\vect{\varpi}_{p,k}^{\mathrm{T}}\vect v_k}{r^3}
\vect{\varpi}_{p,k}^{\mathrm{T}}\right)^{\mathrm{T}}.
\end{align}
% In contrast to local UPA angles, these derivatives are evaluated in the global coordinate frame. The array orientation is accounted for when the measured local angles are transformed into the global angles $\theta$ and $\phi$.
Define the parameter-specific Jacobian blocks as
\begin{align}
\mat K_{\theta,k}&=\left[\nabla_{\vect q}\theta_{1,k}^g,\cdots,
\nabla_{\vect q}\theta_{P,k}^g\right],\\
\mat K_{\phi,k}&=\left[\nabla_{\vect q}\phi_{1,k}^g,\cdots,
\nabla_{\vect q}\phi_{P,k}^g\right],\\
\mat K_{\tau,k}&=\left[\nabla_{\vect q}\tau_{1,k},\cdots,
\nabla_{\vect q}\tau_{P,k}\right],\\
\mat K_{f,k}&=\left[\nabla_{\vect q}f_{1,k},\cdots,
\nabla_{\vect q}f_{P,k}\right],
\end{align}
where each block belongs to $\mathbb R^{3\times P}$. The Jacobian matrix is expressed as $\mat K_k=
\begin{bmatrix}
\mat K_{\theta,k}&\mat K_{\phi,k}&\mat K_{\tau,k}&\mat K_{f,k}
\end{bmatrix}\in\mathbb R^{3\times4P}.$
% \begin{equation}
% \mat K_k=
% \begin{bmatrix}
% \mat K_{\theta,k}&\mat K_{\phi,k}&\mat K_{\tau,k}&\mat K_{f,k}
% \end{bmatrix}\in\mathbb R^{3\times4P}.
% \end{equation}
Thus, the CRLB is deduced as 
$\text{CRLB}_{k}=
\left(
\mat K_k\mat F_k\mat K_k^{\mathrm{T}}
\right)^{-1}.$
% \begin{align}
% \text{CRLB}_{k}=
% \left(
% \mat K_k\mat F_k\mat K_k^{\mathrm{T}}
% \right)^{-1}.
% \end{align}

% Because the receiver noises are independent across APs, the parameter-domain FIM contains no cross-AP terms, as reflected by the diagonal $P\times P$ submatrices above. The position FIM and CRLB are
% \begin{align}
% \mat J_k(\vect p)&=\mat K_k\mathbf{F}_k(\vect p)\mat K_k^{\mathrm{T}}
% =\sum_{p=1}^{P}p_p\mat J_{p,k}^{(1)},\\
% \mat C_k(\vect p)&=\mat J_k^{-1}(\vect p),\\
% \operatorname{PEB}_k&=\sqrt{\tr(\mat C_k(\vect p))}.
% \end{align}
% For $K$ targets, the RMSE lower bound consistent with averaging the squared error over all $3K$ coordinates is
% \begin{equation}
% \operatorname{RMSE}_{\rm CRLB}=
% \sqrt{\frac{1}{3K}\sum_{k=1}^{K}\operatorname{PEB}_k^2}.
% \end{equation}
% These relations establish the power-affine FIM in (\ref{eq:power_linear_fim}) and complete the CRLB derivation.

\bibliographystyle{IEEEtran}
\bibliography{IEEEabrv,ref}

\end{document}